\documentclass[journal abbreviation, manuscript]{copernicus}

\begin{document}
\nolinenumbers

\title{Summertime midlatitude circulation trends: important mechanisms, their representation in a seasonal prediction system, and the role of external forcing}


\Author[1]{Jacob W.}{Maddison}
\Author[1]{Daniel J.}{Befort}
\Author[1,2]{Michael}{Mayer}
\Author[1,3]{Antje}{Weisheimer}

\affil[1]{European Centre for Medium-Range Weather Forecasts, Reading, UK and Bonn, Germany}
\affil[2]{Department of Meteorology and Geophysics, University of Vienna, Vienna, Austria}
\affil[3]{NCAS, University of Oxford, Atmospheric, Oceanic and Planetary Physics, Oxford, UK}

\correspondence{J.W. Maddison (jacob.maddison@ecmwf.int)}

\runningtitle{Summertime midlatitude circulation trends}

\runningauthor{Maddison et al.}

\received{}
\pubdiscuss{} 
\revised{}
\accepted{}
\published{}


\firstpage{1}

\maketitle
\newline

\begin{abstract}
Several recent extremely hot boreal summers have featured a Northern Hemisphere extratropical circulation pattern resembling an amplified circumglobal Rossby wave. Consistent with this, upper-level circulation trends in reanalyses over recent decades exhibit a pronounced wave-5 pattern. However, these trends are substantially weaker in initialized seasonal hindcasts from ECMWF and in free-running CMIP climate simulations. Here, we investigate the mechanisms driving the circulation trends in reanalysis and why seasonal hindcasts fail to reproduce their magnitude. We show that midlatitude Rossby wave trends are linked to changes in the subtropics. In particular, subtropical Rossby wave sources associated with the Indian summer monsoon promote large-scale wave patterns resembling the observed circulation trend, while the wave source itself exhibits a significant positive trend over the recent period. Both this trend and the model response to the Rossby wave source are weaker in the seasonal hindcasts, potentially explaining their weaker circulation trends and pointing to deficiencies in the representation of, and/or response to, the monsoon. We further investigate the role of external forcing, particularly CO$_2$, using novel counterfactual seasonal hindcast experiments in which anthropogenic forcing since 1993 is either held constant or amplified. Amplifying CO$_2$ forcing improves the simulated circulation trends, suggesting that the model response to increasing CO$_2$, including its influence on ocean warming, may be too weak. Our results highlight the importance of accurately representing the Indian summer monsoon and its forced response to climate change for simulating and projecting large-scale circulation changes affecting Europe, with important implications for regional extreme-temperature events. 
\end{abstract}

\section{Introduction}

As climate change drives temperature increases across the globe, the rate of warming is varying regionally, with European temperatures rising faster than the global average, at a rate of 0.56 $\pm$ 0.15$^{\circ}$C per decade (1996--2025), compared to 0.4 $\pm$ 0.06$^{\circ}$C for the land globally \citep{C3S2026}. The relatively strong warming in Europe has been attributed to changes in atmospheric circulation \citep{Horton2015, Singh2023, Vautard2023}. The direct thermodynamic warming associated with increased greenhouse gases is compounded by dynamical changes to the atmospheric circulation that are favourable for increased temperatures. Indeed, there has been a trend in the midlatitude upper-level circulation in recent decades towards a more amplified wavy flow \citep{Teng2022, Happe2025, Marcet2026}. The phase of the wave pattern is conducive for increased temperatures in Europe (i.e. Europe lies at the centre of a high-pressure, anticyclonic anomaly). It remains an open question as to what extent atmospheric circulation changes are a forced response to climate change, or simply a manifestation of the natural internal variability of the climate system, and therefore if we expect such trends, and their impacts, and in particular their impacts on European temperatures, to continue into the future.

The summer of 2026 serves as a pertinent example of extreme European temperatures induced by an amplified upper-level circulation. Numerous all-time temperature records were broken across the region and many places dealt with extremes in terms of drought, wildfires, and low river levels, all of which driven by persistent anticyclonic circulation anomalies \citep{C3Ssummer2026}. Similar such summers may occur increasingly often if current circulation trends persist. However, circulation trends contain considerable uncertainty \citep{Shepherd2014, Shaw2024, Dunkl2026}. This is because the natural internal climate variability in the midlatitudes is often larger than the forced trend \citep{Deser2012, Mckinnon2018, Shaw2024}, plus the fact that models have errors in their circulation response to external climate forcing \citep{Shepherd2014}. Whilst the trends that are already being observed in atmospheric circulation contain uncertainties, the impact of such circulation changes on temperature extremes is well known. The atmospheric circulation controls, to a large extent, the day-to-day weather variability in the midlatitudes, including the occurrence of extremes \citep{Cassou2005, Andrade2012, Pfahl2014, Faranda2023}. Extremely high summer temperatures can be realised under persistent, anticyclonic conditions (often referred to as atmospheric blocking). Warming occurs as a result of the combined effects of the advection of warm air masses from subtropical regions, direct solar radiation in the clear sky environment, and adiabatic warming due to subsidence in the anticyclone \citep{Pfahl2012, Bieli2015, Sousa2018}. Soil moisture feedbacks can further amplify temperatures anomalies via changes to evapotranspiration and surface fluxes of sensible heat \citep{Stefanon2014, Garcia2026}. 

Midlatitude circulation patterns in summer are partly driven by hemispheric teleconnections originating in (sub)tropical regions. Trends in the midlatitude circulation may therefore be related to trends in the (sub)tropics. The atmospheric response to boundary condition anomalies (e.g. tropical SSTs) is not as strong or consistent in summer as it is in winter, because the atmospheric circulation in boreal summer is generally weaker. For example, the jetstream reduces in speed \citep{Straus2003}, cyclones decrease in number and intensity \citep[e.g.][]{Ulbrich2009, Weijenborg2026}, and near-tropopause potential vorticity gradients are not as sharp \citep{Postel1999}, all due to the weaker equator-to-pole temperature gradient observed in the summer hemisphere. As a result, the summertime circulation in midlatitudes is less predictable, and identifying remote processes that drive midlatitude circulation is challenging. 

One robust feature of the summer circulation in the midlatitudes is known as the circumglobal teleconnection \citep[CGT,][]{Ding2005}. The CGT is a leading mode of upper-tropospheric variability in summer and resembles an amplified Rossby wavenumber 5 pattern with distinct centres of action across the northern hemisphere centred along the subtropical jetstream. Variability in diabatic heating associated with the Indian summer monsoon (ISM) is the primary driver of the CGT \citep{Ding2005}. Seasonal variations in ISM rainfall drive variability in upper-level divergence which induces circulation anomalies close to the climatological subtropical jet (to the NW of India). These can initiate the downstream development of Rossby waves \citep{Hoskins1993, Beverley2021}. Whilst there is a significant correlation between the CGT and ISM \citep{Beverley2019}, the causal link between them is not one directional: not only can changes in the ISM circulation trigger a Rossby wave response along the subtropical jet, but a Rossby wave train initiated over Europe can also influence the ISM \citep{Ding2005, Ding2007}. 

Other summertime teleconnection patterns have been documented. The British–Baikal Corridor pattern is a Eurasian Rossby wave train along the polar front jet \citep{Xu2019, Xu2026}, with four centres of action extending from Great Britain to Lake Baikal. The Silk Road Pattern is a wave train along the subtropical jet, closely related to the CGT \citep{Li2021}, but confined to Eurasia and considered an internal mode of the upper-level summer circulation over Eurasia \citep{Zhou2019}. These teleconnections are associated with waves along the polar front jet and subtropical jet, respectively. A confined, intense jet in either the subtropics or high latitudes can act as a waveguide \citep{Hoskins1993, Xu2021} and establish hemispheric Rossby wave trains that can become quasi-stationary \citep{Kornhuber2017, Coumou2018} and drive hemispheric temperature extremes \citep{Schubert2011, Coumou2014, Kornhuber2020}.

It is common in the climate change community to analyse free running climate model simulations when tasked with studying trends in the climate system \citep{IPCC}. An alternative is to use initialised seasonal predictions to construct a continuous time series of the climate and analyse trends therein \citep{Beverley2023, Mayer2025}. There are some benefits to this approach. Firstly, initialising the model each year to the observed state of the climate keeps the model closer to reality and important modes of variability of the model, such as ENSO, remain close to those observed thanks to the forecast skill on seasonal timescales. Also, initialised seasonal predictions are run routinely at several operational weather prediction centres around the globe and therefore do not require large additional resources. Finally, model biases are typically smaller than in free running climate models. It has been shown, however, that considerable trend errors are also present in seasonal prediction systems \citep{Beverley2023, Mayer2025}, and that they develop rapidly (within weeks) following initialisation \citep{Beverley2024}. This suggests some biases are inherent to the model regardless of how it is initialised or the length of its integration. Identifying and reducing sources of model error in seasonal prediction systems may therefore help reduce errors in free running climate simulations (assuming some biases are common across models) and ultimately provide a route to improving climate trend estimates.

Attributing climate trends to different individual external forcings requires model experimentation, such as that coordinated as part of the Detection and Attribution Model Intercomparison Project \citep[DAMIP,][]{Gillett2016} and the Large Ensemble Single Forcing Model Intercomparison Project \citep[LESFMIP,][]{Smith2022}. These experiments are designed to quantify the role of individual external climate forcings in the climate system by running historical and future simulations with only one individual external forcing included, such as greenhouse gases, anthropogenic aerosols and natural (solar and volcanic) forcing. Recently, \citet{Marcet2026} used LESFMIP simulations to show that the observed upper-level circulation trend appears to be a forced response associated to anthropogenic aerosols emission changes. An underlying assumption of the LESFMIP protocol is that individual external forcings combine linearly to give the full forced response, which in practice may not always be the case. Recently, \citet{Mayer2026} used an intialized seasonal forecast system to assess the role externals forcings in the climate system. In contrast to the approach from LESFMIP, for these experiments single external forcings are removed or amplified rather than included individually.

Here, we investigate possible drivers of the summertime atmospheric circulation trends, with a focus on the ISM-CGT mechanism. We also use the experiments introduced in \citet{Mayer2026} to explore the role of external forcing in the midlatitude summer circulation trend and its associated mechanisms. The research presented is aimed at answering the following three questions:
\begin{enumerate}
    \item Is the summer midlatitude circulation trend related to changes in Rossby waves triggered by the ISM as part of the CGT mechanism?
    \item How well is the circulation trend, and associated physical mechanisms, represented in ECMWF's seasonal prediction system?
    \item What is the role of external forcing due to CO$_2$ in the summer circulation trend? 
\end{enumerate}
It is worth noting here that the processes relevant for these research questions operate on different time scales: the circulation trend of interest is a multi-decadal feature of the climate system, yet we are also interested in seasonal drivers of amplified Rossby wave patterns, themselves generated via synoptic time-scale Rossby wave propagation. The relevant time scale is emphasised in the text.

The article is structured as follows. The data used and the methods employed in this study are described in section~\ref{sec:datameth}. The long-term summertime circulation trend is compared in observations and the seasonal hindcasts in section~\ref{sec:trend}. In section~\ref{sec:cgtism}, trends and seasonal variations in the CGT and ISM are presented and discussed in relation to the circulation trend. The synoptic timescale Rossby wave response to subtropical forcing is diagnosed in section~\ref{sec:dailyrws}, along with an analysis of the role of the subtropical jet. We discuss our findings in section~\ref{sec:discuss} and conclude in section~\ref{sec:con}.

\section{Data and methods}
\label{sec:datameth}
\subsection{Data}
\label{sec:data}

Data from the fifth generation of ECMWF's reanalysis \citep[ERA5,][]{Hersbach2020} are used here as an estimate of the true evolution of the climate system. In the majority of analyses in this paper, monthly mean values of tropospheric circulation relevant variables (zonal and meridional winds and geopotential height at 200 hPa plus meridional wind at 850 hPa, written as u200, v200, z200 and v850, respectively) are used. Daily values of u200, v200 and z200 are also included in the analysis described in Section~\ref{sec:dailyrws}. For the analyses, we consider only boreal summer months (JJA) in the period 1993--2023 and all data are interpolated onto a common 0.5$\times$0.5 degree grid. 

The seasonal hindcast data used is that introduced in \citep{Mayer2026}. The data are produced using an experimental version of ECMWF's seasonal prediction system (Cycle 49R2) that is close to the configuration of the next operational seasonal prediction system (SEAS6), the successor of the current operational seasonal prediction system at ECMWF, SEAS5 \citep{Johnson2019}. The hindcasts are initialised with 51 ensemble members on 1 May each year in the period 1993--2023 (in alignment with the C3S seasonal hindcast database) and run for 7 months. We consider forecast months 2--4 (JJA).

The set of hindcast experiments included in this article are briefly summarised below. For full details, the reader is referred to \citet{Mayer2026}. Counter-factual experiments are run in which anthropogenically forced climate change (since 1993) is either amplified or muted. To do this, changes to the atmospheric radiative forcing from CO$_2$ and changes to the ocean and sea-ice initial conditions (ICs) are implemented. The main experiments are:
\begin{itemize}
    \item Control (CTRL): forecast with unperturbed, realistic radiative forcing and unperturbed ocean and sea-ice ICs (akin to the operational seasonal forecast).
    \item Constant CO$_2$/ocean (CONST): CO$_2$ concentrations are kept constant at 1993 levels and the estimated forced pattern of climate change is removed from the ocean and sea-ice ICs after 1993.
    \item Double $\Delta$CO$_2$/ocean (DOUB): the rate of annual CO$_2$ increase is doubled after 1993 and the estimated climate change forced pattern in the ocean and sea-ice ICs is doubled every year after 1993.
\end{itemize}
Experiments included to test additional sensitivities are:
\begin{itemize}
    \item Double $\Delta$CO$_2$: the rate of annual CO$_2$ increase is doubled after 1993 but the ocean and sea-ice ICs are left unperturbed.
    \item Constant CO$_2$/ocean/LAND (CLIM-LAND): a repeat of the CONST experiment but, in addition to the ocean and sea-ice ICs, the land ICs are also kept constant. Climatological land values based on a 30-year mean centred on 1993 are used.
\end{itemize}
The ocean and sea-ice ICs need to be modified in the hindcast runs to estimate the accumulated impact of the altered atmospheric radiative forcing (i.e. we need to estimate how much the ocean ICs are expected to warm when the rate of CO$_2$ increase is doubled in the DOUB experiment). To estimate the climate change forced pattern of ocean temperature changes, \citet{Mayer2026} follow the method in \citet{Leach2024}. The forced pattern is estimated relying largely on observational data, and our forced pattern estimate agrees well with other methods, such as those presented in \citet{Wills2026}. For full methodological details the reader is referred to \citet{Mayer2026}.

Additional data is included in the analyses from the sixth phase of the Coupled Model Intercomparison Project \citep[CMIP6,][]{Eyring2016}. Monthly mean z200 is taken from a single member from 27 different CMIP6 models. CMIP6 model data is interpolated to a common 2.5$\times$2.5 degree grid. Given that z200 is a relatively smooth, slowly evolving field this resolution is sufficient for our purpose (we only include the CMIP data to compare z200 trends across models). A list of which CMIP6 models are included is shown in the Appendix.

\subsection{Methods}
\label{sec:meth}

To quantify and explain important processes related to the summertime atmospheric circulation, various diagnostics and indices are used in this study. They are:

\begin{itemize}
    \item Rossby wave source (RWS) diagnostic. Rossby waves can be initiated when circulation anomalies arising from (sub)tropical convection perturb the midlatitude jet stream. The RWS quantifies the potential generation of these Rossby waves based on the upper-level (200~hPa) wind field. It is calculated as:
    \begin{equation}
        RWS = - \zeta D - \mathbf{v}_\chi \cdot \nabla \zeta
    \end{equation}
    where $\zeta$ is the absolute vorticity, $D$ is the horizontal divergence, and $\mathbf{v}_\chi$ is the divergent wind \citep{James1995}.

    \item Subtropical jet (STJ) indices. The strong westerly winds associated with the subtropical jet can act as a waveguide \citep{Hoskins1993}. The latitude of the summer average strongest winds provides an estimate of the location of the STJ at each longitude and the expected centre of wave propagation. As such, we calculate a hemispheric STJ latitude index as the latitude of the maximum JJA-averaged u200. An index for the Asian STJ latitude is then calculated as the average latitude of the STJ index in the region 60--120$^\circ$E.

    The STJ speed is defined as the average of the zonal wind at each STJ point in the region of interest. 

    \item Monsoon Hadley circulation index (MHI). The Indian Summer Monsoon can be thought of as an off-equator large-scale upper-tropospheric heat source at around 20$^\circ$N. A Hadley Circulation will be generated in response to such a heating \citep{Gill1980}. \citet{Goswami1999} introduced an index that quantifies the strength of the Monsoon Hadley Circulation calculated as:
    \begin{equation}
        MHI = \mathrm{v}_{850}^{*} - \mathrm{v}_{200}^{*}
    \end{equation}
    where $\mathrm{v}_{850}^{*}$ and $\mathrm{v}_{200}^{*}$ are the seasonal mean meridional wind anomalies at 850 and 200 hPa, respectively, averaged over the ISM region (defined here as 70--110$^\circ$E, 10--30$^\circ$N). The MHI correlates well with Indian Monsoon rainfall \citep{Goswami1999} and is used here as a circulation relevant descriptor of the strength of the ISM. A more positive MHI indicates a stronger monsoon Hadley circulation.
\end{itemize}

Climate trends are calculated here as the slope of the linear least squares regression. Trends are explored across the hindcast ensemble by constructing a 1000-member bootstrapped ensemble. The bootstrapped ensemble is made by randomly selecting one ensemble member each year between 1993 and 2023 and combining to create a single time series (ensemble members are independent across years as the hindcasts are re-initialised each May). This is repeated 1000 times for different ensemble member combinations. The method assumes that any member from a forecast of a given year is a realistic evolution of the system.

\section{The northern hemisphere summertime midlatitude circulation trend}
\label{sec:trend}

\begin{figure}[ht] 
    \centering
    \includegraphics[width=\linewidth]{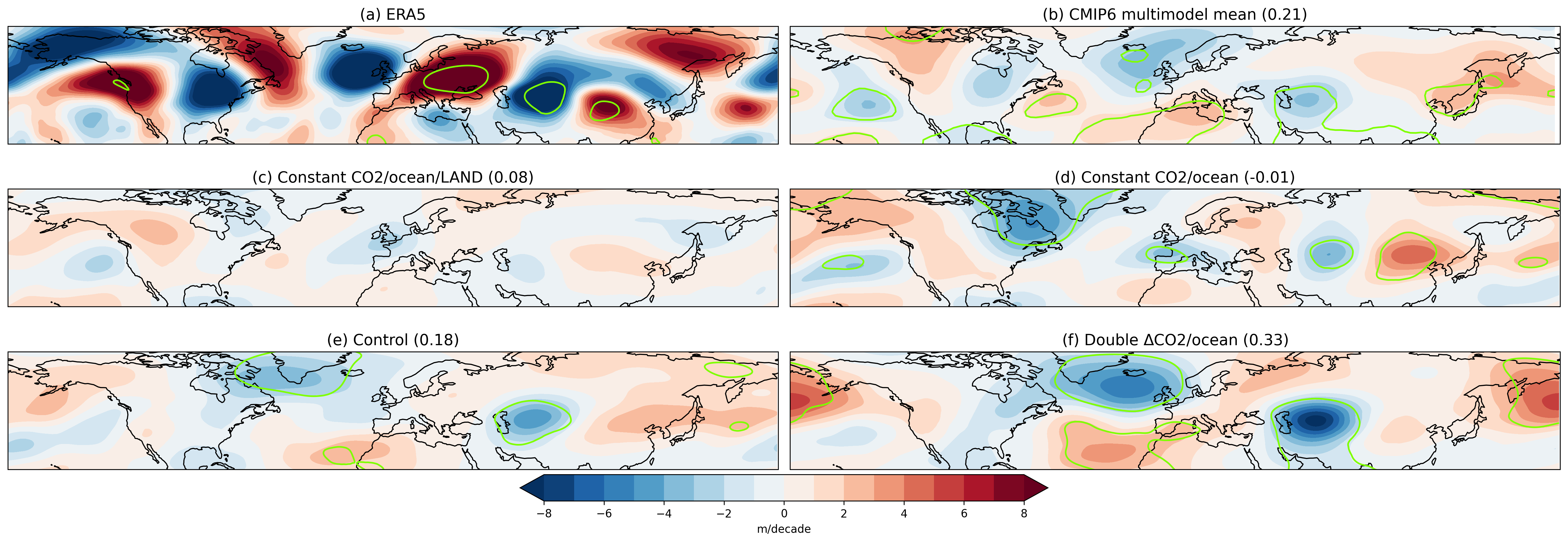}
    \caption{Trends in the 200 hPa geopotential height. Trends are shown in ERA5 (a), the ensemble mean of the CMIP6 models (b), and the ensemble mean of the counter-factual seasonal hindcast experiments (c)-(f). Significant trends are indicated by the green contours (p$<$0.05) and values in panel figures represent spatial correlations between each model trend and ERA5.}
    \label{fig:z200_trend}
\end{figure}

We first present the midlatitude circulation trend found in ERA5 and compare it to the trends seen in the ensemble means of the counter-factual seasonal hindcast experiments and CMIP6 models. The trends are calculated in the JJA-mean non-zonal component of z200 in the period 1993--2023. The non-zonal component of z200 is computed by subtracting the zonal mean from the z200 field and is done to remove the influence of the background warming on the geopotential height field. The trends are shown in Figure~\ref{fig:z200_trend}.

There is a pronounced trend in the upper-level circulation towards a circumglobal wavenumber 5 pattern in ERA5 (Fig~\ref{fig:z200_trend}a), with regions of increasing and decreasing z200 mainly centred along the subtropical jet. Anomalies are also present further poleward (though not significant) and may be related to wave propagation along the polar front jet \citep{Xu2021}. Trends towards higher pressure (anticyclonic) anomalies are evident (and significant) for centres of action over western North America, Europe and China, regions that have experienced extreme heatwaves in recent years \citep{Heeter2023, Tripathy2023, Jiang2023}, and will continue to be at risk if these trends continue.

Model ensemble mean trends are much weaker in amplitude than in ERA5 (note that the colour scale saturates in Fig.~\ref{fig:z200_trend}a), for both the initialised seasonal hindcasts and free running CMIP6 integrations. This is to be expected because the trend is computed in the ensemble mean in both instances and therefore represents only the component of the trend related to external forcing (plus any trend in the predictable component of the circulation) and not that due to random variability of the climate (unlike in ERA5). Some similarities to the observed trend are present in the models (both initialised and free-running): there is some wave-like patterns in the trends, and a robust region of negative trend is found to the NW of India (east of the Caspian Sea). This is the centre of action for the CGT \citep{Ding2005} and suggests that there is a forced change in z200 in this region which may influence Rossby wave propagation via the CGT mechanism. However a coherent, hemispheric wave train is not generally present in either the seasonal or climate integrations, and the wave pattern is not a circumglobal wavenumber 5 pattern.
    
A wave like trend being present in the ensemble mean of seasonal hindcast experiments, as well as the CMIP6 multimodel mean, suggests that a more wavy upper-level circulation is a forced response to climate change. Discrepancies in the phase and structure of the wave like trend may suggest the models do not response strongly enough to the external forcing, or the observed trend is mainly random and not a forced response of the system. The amplitude of the trend pattern generally increases with increased CO$_2$ forcing: the trends in z200 are weakest (and insignificant) in the CLIM-LAND experiment (Fig~\ref{fig:z200_trend}c) and strongest in the DOUB experiment (Fig~\ref{fig:z200_trend}f). This further implies that an amplified wave-like trend pattern is a forced response to climate change. Several aspects of the trend are better captured in the DOUB experiment. The magnitude of the trend is increased for several centres of action, especially the tripole extending from the North Atlantic to Eurasia, and the sign of the trend is generally in better agreement with ERA5, e.g. over North America, the Atlantic and Europe (Fig.~\ref{fig:z200_trend}f). Pattern correlations between the experiment trends and ERA5 reflect this improvement, with an increase in correlation for around 0.0 in CONST to nearly 0.35 in DOUB.

The seasonal hindcast trends shown in Figure~\ref{fig:z200_trend} are based on the ensemble means of JJA-mean z200 (non-zonal). We now consider trends across the bootstrapped ensemble in the seasonal hindcast experiments. This way we compare a single realisation of the climate system as observed in ERA5 to a single realisation of the model. In addition to z200, trends are compared for u200 and v200 to ensure results are robust to choice of circulation-relevant variable. Individual member trends are compared to the ERA5 trend by calculating pattern correlations and root-mean-square-errors (RMSE) between the two. The first metric will reward member trends that resemble waves of the same phase as that in ERA5 (i.e. if wave centres are at the correct locations), and penalise amplified wave trends of different phases. As the CGT mechanism promotes a wave pattern in roughly fixed latitudinal positions, this metric is deemed appropriate for our purpose. The RMSE provides additional information related to the amplitude of the wave pattern (shown in supplementary figure~\ref{fig:rmsedist}).

\begin{figure}[ht] 
    \centering
    \includegraphics[width=\linewidth]{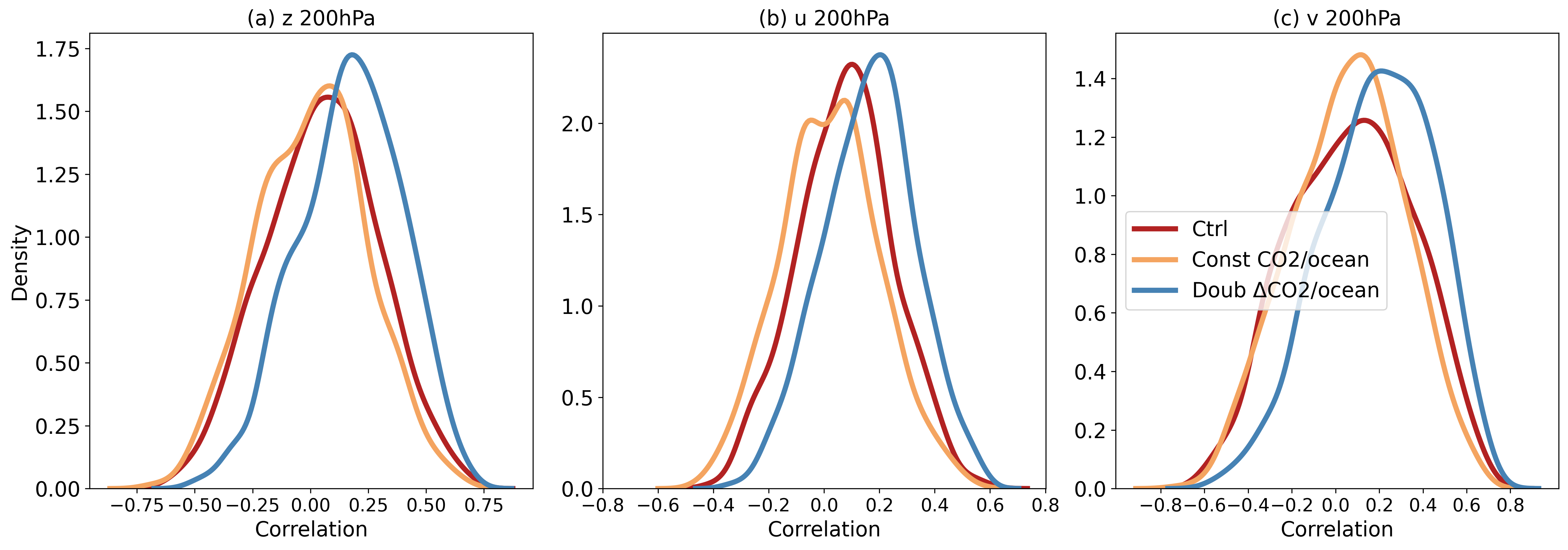}
    \caption{Ensemble distributions of trend pattern correlations. Pattern correlations between the ERA5 trend and individual bootstrapped-ensemble-member trends are shown for (a) the non-zonal component of the geopotential height, (b) the zonal and (c) the meridional wind at 200~hPa.}
    \label{fig:trend_dist}
\end{figure}

Distributions of pattern correlation between the 1000 bootstrapped ensemble member trends (1993-2023) and that in ERA5 are shown in Figure~\ref{fig:trend_dist} for the CTRL, CONST and DOUB hindcast experiments. For each variable, there is a general shift to the right in the distributions when the forcing from CO$_2$ is amplified, suggesting trends are more likely to be similar to ERA5 when the forcing from CO$_2$ is increased. This is consistent with the ensemble mean correlations shown in Figure~\ref{fig:z200_trend}. The CONST and CTRL distributions are more similar but generally the correlations are higher in CTRL than CONST. Distributions shift in a similar manner when considering RMSEs (Fig.~\ref{fig:rmsedist}), suggesting both the phase and amplitude of the wave pattern is improved in DOUB. The apparent improvement in the representation of the upper-level circulation with increasing CO$_2$ forcing suggests the model may not be responding strongly enough to changes in CO$_2$ and the associated oceanic warming pattern. The additional experiment in which CO$_2$ emissions are increased, but ocean and sea ice ICs kept as in CTRL, suggests the main changes in DOUB arise from the forced ocean warming pattern and not increased CO$_2$ emissions themselves (not shown).

In the following sections, we explore processes that may be related to, or driving, the observed multi-decadal circulation trend just discussed. We focus on recent seasonal variations in the CGT and related mechanisms as the trend pattern closely resembles the canonical wave number 5 response of the CGT (in its negative phase), and the robust model trend in z200 in the region (Fig.~\ref{fig:z200_trend}). The ability of the seasonal hindcasts to represent these mechanisms is also explored.

\section{The circumglobal teleconnection and Indian summer monsoon}
\label{sec:cgtism}

The midlatitude circulation is highly variable with rapid and frequent development of weather systems that are steered by the background flow in a seemingly random manner. Predictability of the midlatitude circulation on subseasonal to seasonal timescales can be realised through teleconnections from subtropical or tropical regions \citep[e.g.][]{Lee2019}: large-scale Rossby wave trains can develop in response to forcing and cause consistent circulation anomalies on seasonal time scales. The CGT, a Rossby wave train along the subtropical jet with a characteristic wave number 5 pattern, is associated with variability in a specific region to the east of the Caspian Sea, where changes in z200 are modulated by the ISM. We refer to this region, specifically 35--40$^\circ$N, 60--70$^\circ$W, as the Ding and Wang region (D$\&$W hereafter), after \citet{Ding2005}, who first identified this region's importance for the CGT.

\begin{figure}[ht] 
    \centering
    \includegraphics[width=0.9\linewidth]{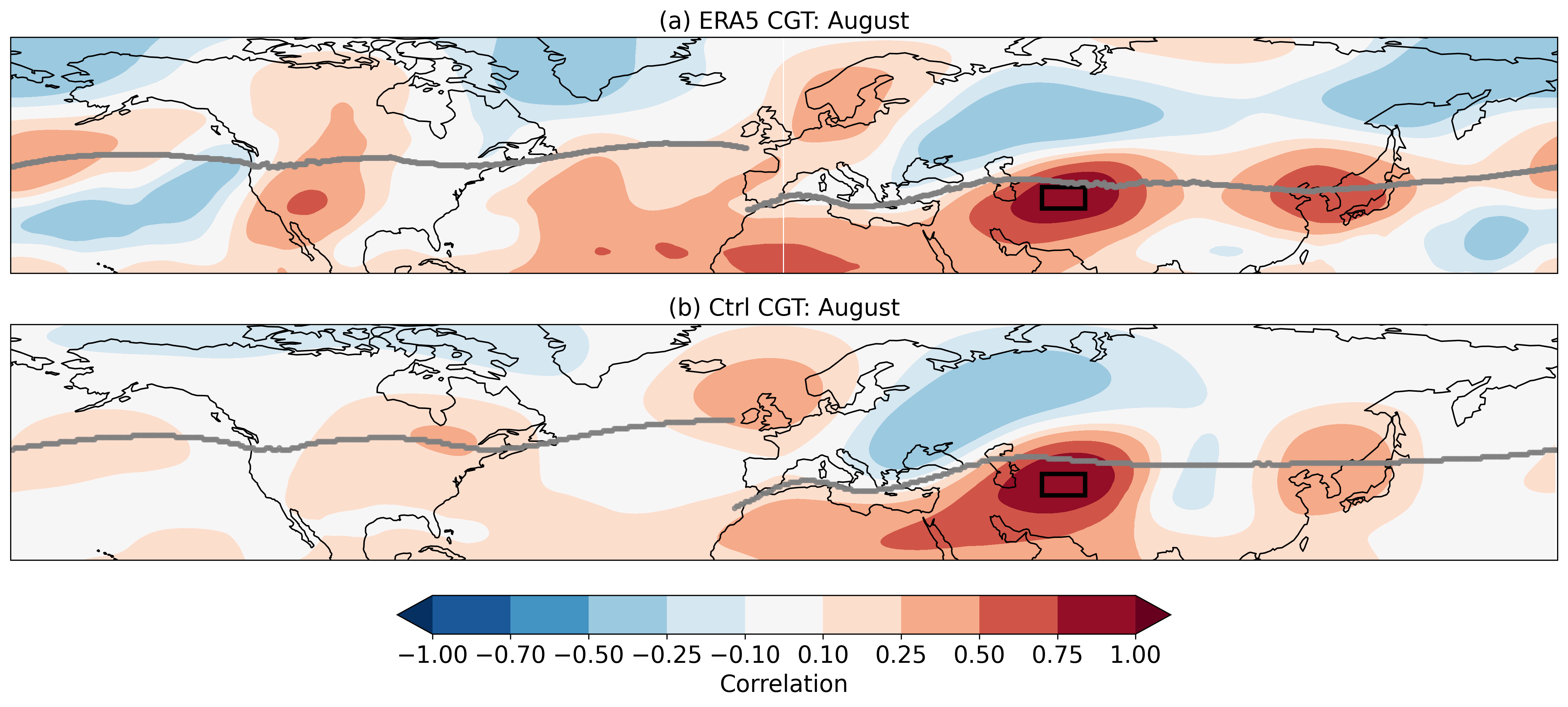}
    \caption{The circumglobal teleconnection: temporal correlations of the interannual variability between geopotential height at 200 hPa averaged in the Ding and Wang region (black box) and at each other grid point. Correlations are shown for August in (a) ERA5 and the (b) ensemble mean of the control experiment. Grey lines in each panel identify the respective position of the summer subtropical jet in each dataset.}
    \label{fig:cgt}
\end{figure}

The CGT is compared in ERA5 and the CTRL experiment for August (note this is four months into the forecast run) between 1993 and 2023 in Figure~\ref{fig:cgt}. It is evident as strong positive temporal correlations in the monthly variability in geopotential height between the D$\&$W region and distinct regions across the northern hemisphere. This correlation identifies a coherent wave pattern extending from Eurasia across the Pacific and to North America and the North Atlantic. The wave pattern is generally centred along the subtropical jet (grey contours in Fig.~\ref{fig:cgt}). The positive phase of the CGT is shown in Figure~\ref{fig:cgt}, with a high pressure anomaly to the NW of India.

The model representation of the CGT is shown in Figure~\ref{fig:cgt}(b). The ensemble mean of CTRL reproduces some aspects of the CGT, particularly the circulation centred around the D$\&$W region. The high-low-high correlation (wave pattern) extending from Europe to central Asia is well captured, both in pattern and amplitude, as is the centre of action over Eastern Asia/Japan. The high correlations over the Pacific and North America are largely absent in the model. This suggests that the monthly variability over North America is not related to that in the D$\&$W region in the model and may be caused by a poor representation of hemispherically-propagating Rossby waves (on synoptic time scales) in the models. Alternatively, the lack of correlation may arise from waves propagating with different phases across the ensemble and therefore averaged out in the mean. However, amplified wave-like correlations of different phase are not evident in individual ensemble members, with the CGT pattern similar to the ensemble mean when calculated in individual members, suggesting the model struggles to capture hemispheric wave propagation (not shown). This is further explored in section~\ref{sec:dailyrws}.

\begin{figure}[ht] 
    \centering
    \includegraphics[width=\linewidth]{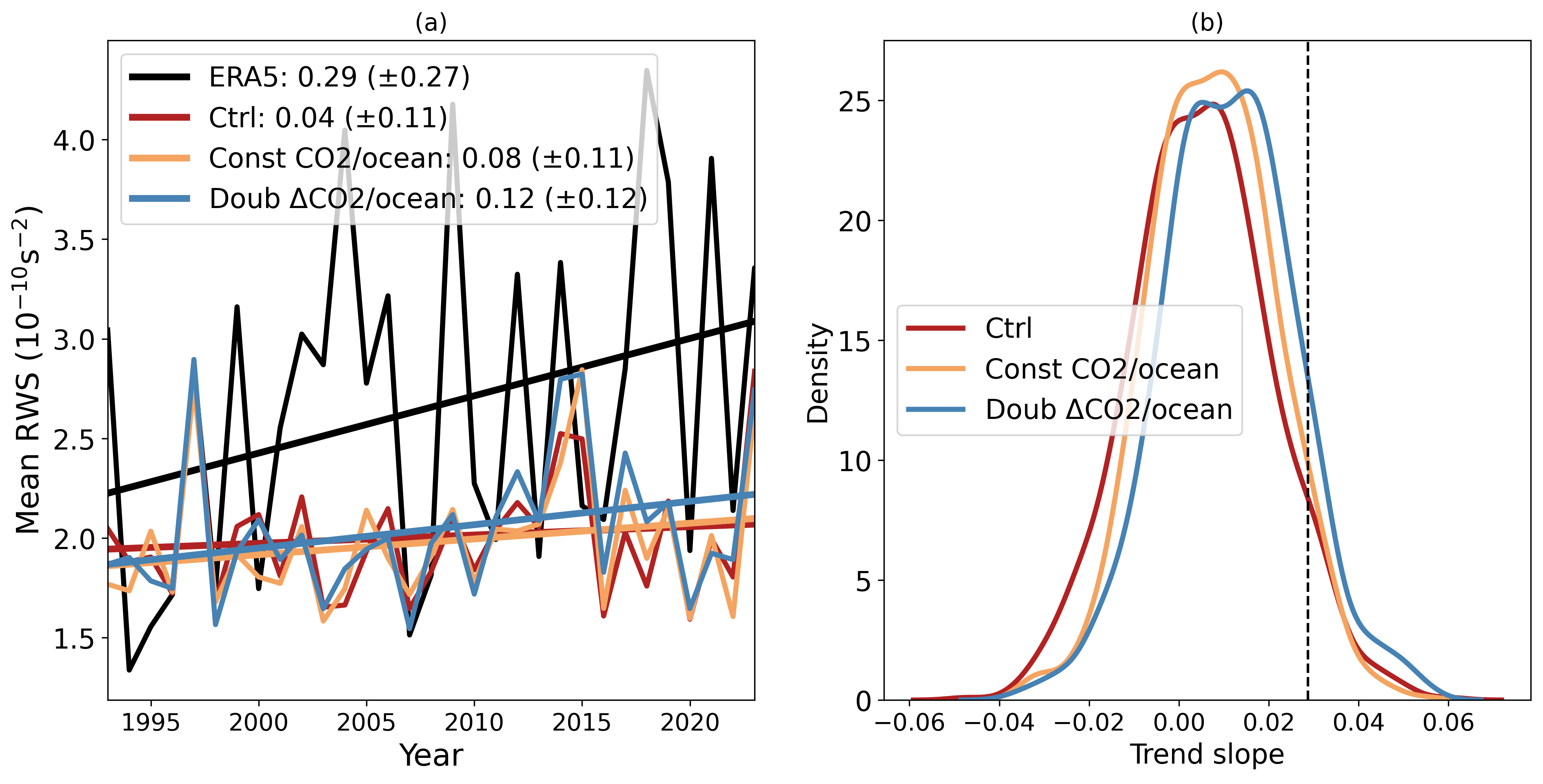}
    \caption{Variability and trends in the RWS. (a) Time series of the JJA averaged RWS in the D$\&$W region smoothed with a 5-year running mean in ERA5 and the ensemble mean of the experiments. Values of the trend (RWS/decade) in each dataset are shown in the legend, together with respective 90$\%$ confidence interval estimates. (b) Distributions of trend slopes across the bootstrapped experiment ensembles. The vertical dashed line in (b) indicates the ERA5 trend slope.}
    \label{fig:rws_trend}
\end{figure}

To better understand the dynamical processes associated with the CGT, we now consider the RWS diagnostic (see section~\ref{sec:meth}). The RWS diagnostic is used to identify summers when average conditions are favourable for the initiation of Rossby waves. We first consider annual time series of JJA mean RWS in the D$\&$W region, which provide an estimation of the total wave forcing across the season in this region and how it has changed in recent decades, and is shown in Figure~\ref{fig:rws_trend}. There is a significant positive trend in ERA5 in the RWS in the D$\&$W region. This suggests an increasing likelihood of Rossby wave initiation in this region and is consistent with the trend towards a more wavy upper-level flow. 

The trends are weaker in the seasonal hindcast experiment ensemble means, though they are still positive (but not significant). The ensemble mean time series have correlations with ERA5 of around 0.3, suggesting some predictability, or forced signal, in the increasing RWS (not shown). DOUB has the strongest positive trend in its ensemble mean (closer to ERA5) whilst the inter-annual variability remains very similar across the experiments. Trends in the RWS are also calculated separately for each member of the bootstrapped ensemble and are summarised in Figure~\ref{fig:rws_trend} (b). The trend distribution in bootstrapped ensemble members is shifted to higher values (closer to ERA5) in DOUB. In particular, there is a considerably higher probability for an ensemble member trend to be close to, or exceed, the ERA5 trend (dashed line in Fig.~\ref{fig:rws_trend}b) in DOUB compared to the other experiments. The improved RWS trend in DOUB is consistent with the improved circulation trend in this experiment (Fig.~\ref{fig:z200_trend}). This agrees with the hypothesis that more frequent, strong RWS events, which are becoming more likely with the observed positive trend in RWS, allow for more frequent CGT-like Rossby wave patterns and this is contributing to the trend towards a more wavy circulation. The casual relationship between the RWS and Rossby wave development is explored in section~\ref{sec:dailyrws}.

\begin{figure}[ht] 
    \centering
    \includegraphics[width=0.85\linewidth]{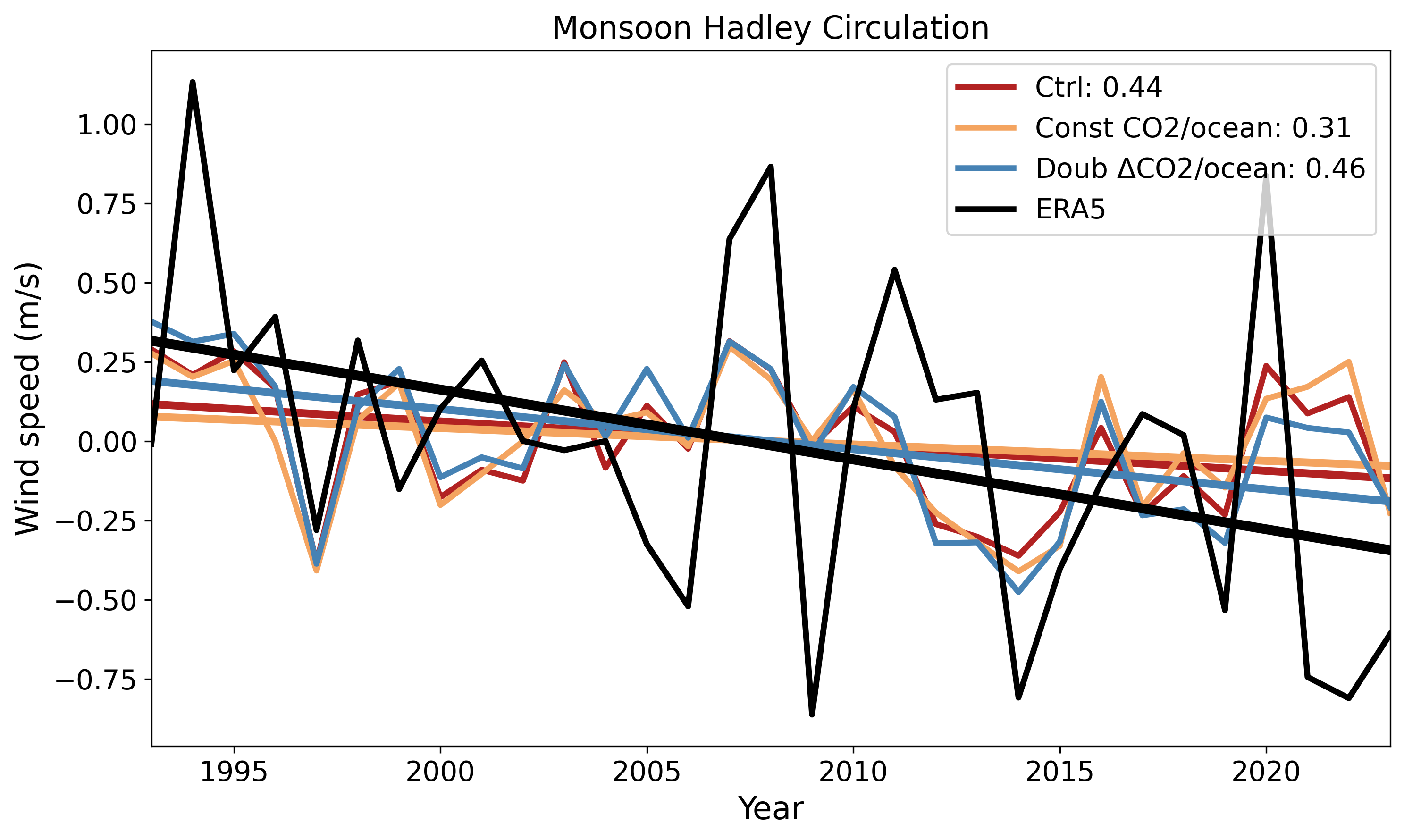}
    \caption{Time series of the Monsoon Hadley circulation index, defined as the vertical wind shear between 850 and 200 hPa in the monsoon region (defined as 70--110$^\circ$E, 10--30$^\circ$E). Values in the legend show temporal correlation between the ensemble mean time series and ERA5.}
    \label{fig:MHI}
\end{figure}

The CGT and RWS have been shown to vary in response to changes in the intensity of the ISM \citep{Ding2005, Beverley2021}. Seasons with anomalously intense or weak ISM rainfall exhibit anomalous hemispheric Rossby wave patterns of opposite phases. The Rossby wave train can develop in opposite phases via increased or decreased upper-level divergence (which induce either positive and negative pressure anomalies) in the region of the subtropical jet, both of which can excite downstream wave development. To understand how the ISM has changed in recent decades, we calculate the MHI, a measure of the strength of the monsoon Hadley circulation (based on the meridional wind shear, see section~\ref{sec:meth}). Time series of JJA-mean MHI are shown in Figure~\ref{fig:MHI} for ERA5 and the seasonal hindcast experiments.

The strength of the monsoon circulation has decreased in ERA5 in recent decades (Fig.~\ref{fig:MHI}), as found in previous studies \citep{Saha2014, Kumar2020, Wadhai2026}. A weakening monsoon is related to an accelerated warming in the Indian ocean reducing the land-sea temperature contrast that drives the monsoon \citep{Rao2010, Roxy2015} and increasing aerosol emissions over the Indian subcontinent \citep{Bollasina2011}. The reducing intensity of the ISM is well captured in the seasonal hindcast experiments. Here, it is useful to compare results from the CLIM-LAND experiment as the other experiments are all initialised from the same land ICs, which may be influencing the land-sea contrast driving the monsoon. The evolution of the monsoon is very similar in the CONST and CLIM-LAND experiments (Fig~\ref{fig:mhiland}). We therefore conclude land temperatures are not playing an important role here (ocean temperatures are more important). The interannual variability in monsoon strength is also well represented by the model, with the temporal correlation between the ensemble mean of CTRL and ERA5 around 0.45. The DOUB experiment has an improved representation of the monsoon circulation in terms of both trend magnitude and interannual variability (temporal correlation) with ERA5, potentially related to the stronger Indian Ocean SST trends in DOUB \citep{Mayer2026}.

\subsection{Seasonal link between the monsoon, Rossby wave source and midlatitude circulation}

\begin{figure}[ht] 
    \centering
    \includegraphics[width=\linewidth]{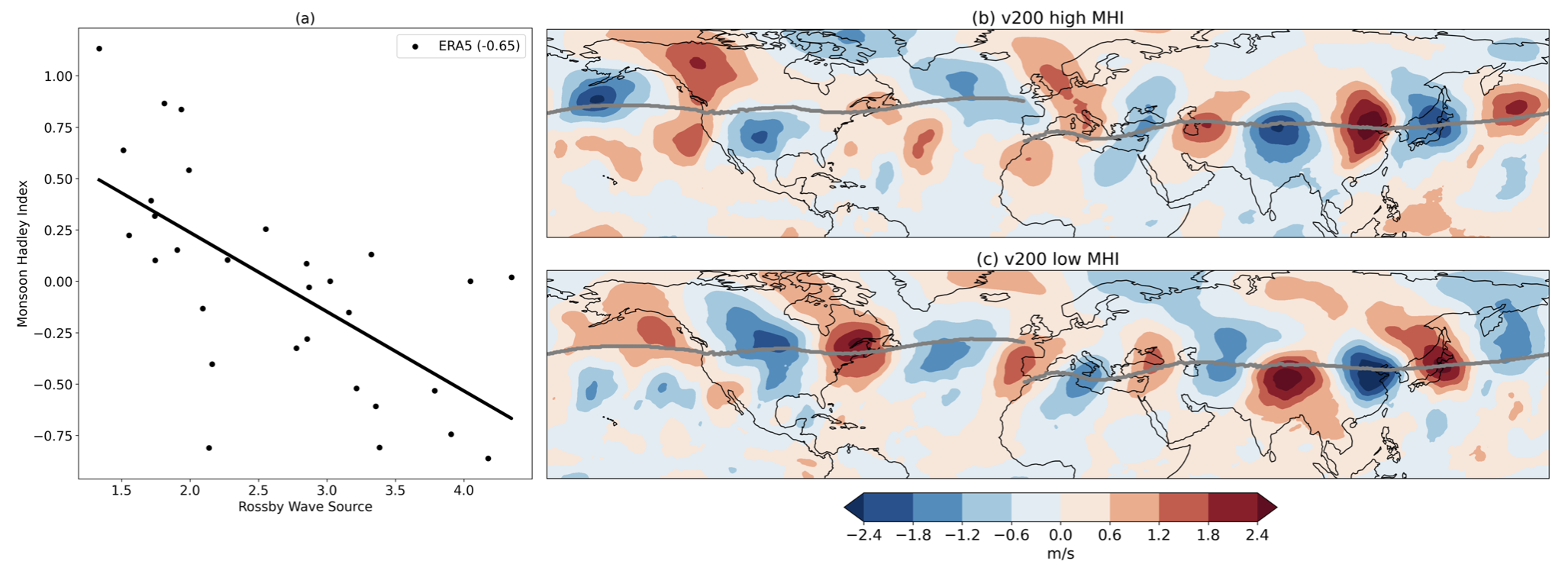}
    \caption{(a) JJA mean MHI values compared with seasonally averaged RWS in the D$\&$W region in ERA5. (b) ERA5 composite anomalies of the meridional wind at 200~hPa for seasons when the ISM is anomalously strong. (c) As in (b) but for weak ISM years. Grey lines in each panel identify the position of the summer subtropical jet in ERA5.}
    \label{fig:mhi_rws}
\end{figure}

So far in this paper it has been shown that, in recent decades: the ISM has weakened, the RWS in the region central to the CGT has increased, and there has been a trend towards an amplified wave number 5 pattern in the upper-level circulation. Whilst consistent, these trends do not show any causal links between these features. We hypothesise these processes are indeed linked, with changes in the monsoon circulation driving increased Rossby wave development along the STJ, which contributes to the circulation trend seen in reanalysis. To test this, we next explore how the ISM relates to the RWS on seasonal time scales, as well as its direct influence on the circulation over the Northern Hemisphere. The relationship between the monsoon circulation, the RWS and upper-level circulation on seasonal time scales is summarised in Figure~\ref{fig:mhi_rws}.

The seasonal relationship between the MHI and the RWS diagnostic is compared in ERA5 in Figure~\ref{fig:mhi_rws} (a). There is a significant (negative) correlation between the JJA mean MHI and JJA mean RWS in the D$\&$W region in ERA5, showing seasons with a decreased MHI tend to have an increased seasonally-averaged RWS. There are also a significant negative correlations between the seasonal mean MHI and D$\&$W RWS in the hindcast experiments (Fig.~\ref{fig:modelmhicomp}), albeit with weaker correlations (around -0.15). For summers when the ISM (and MHI) is strong, the RWS in the D$\&$W region tends to be weaker. This may appear contradictory, but relates to the region in which the RWS is calculated. The D$\&$W region is location away from the core monsoon region (black box in Fig.~\ref{fig:cgt}). A strong monsoon typically induces a high pressure anomaly to the NW of India, associated with upper-level convergence, which corresponds to a low RWS value (further discussed in section~\ref{sec:dailyrws}). In the following section we demonstrate that a low RWS value does not signify weak Rossby wave activity but rather an amplified wave of opposite phase as to those found for a large RWS value (i.e. the negative phase of the CGT).

Circulation anomalies are now calculated for summers with either strong or weak ISMs. Defining strong and weak ISM years as those above the 80th or below the 20th percentile, respectively, composites of the meridional wind at 200~hPa are compared between the two sets of years (Fig.~\ref{fig:mhi_rws}b,c). Given that we only consider 31 years of data (1993-2023), each composite contains only 6 years and will be somewhat uncertain. Repeating with weaker or stricter definitions of strong and weak ISM years (and therefore more or fewer years in the composites) yields consistent results (not shown). 

Anomalies in v200 are shown for strong and weak monsoon years in Figure~\ref{fig:mhi_rws}b, c. There is a clear circulation response when the ISM is either strong or weak (regardless of the average RWS in that season). The response resembles a wave-like anomaly predominantly along the STJ with a wavenumber 5 or 6 pattern, consistent with the CGT mechanism. The wave pattern is largely symmetrical for strong and weak monsoon seasons, demonstrating amplified wave events are found for both very low and high MHI values (further demonstrated in section~\ref{sec:dailyrws}). 

Equivalent circulation anomalies for the CTRL experiment are shown in Figure~\ref{fig:modelmhicomp}. Circulation anomalies are well captured in the eastern hemisphere, with a wave train along the subtropical jet extending from Europe to the West Pacific. No large anomalies are found over North America and the North Atlantic, again suggesting the model struggles to produce Rossby waves that propagate hemispherically.

The relationship between the MHI and RWS on seasonal timescales and the clear circulation response to changes in monsoon strength support the hypothesis that these processes are linked and varying conjointly. The analyses up until this point have focused on seasonal means and decadal trends. As the CGT is driven by Rossby wave propagation, which occurs on synoptic time scales, we explore the relationship between the ISM, RWS and Rossby wave development on synoptic timescales in the next section.

\section{Circulation response to subtropical forcing}
\label{sec:dailyrws}

\begin{figure}[ht] 
    \centering
    \includegraphics[width=\linewidth]{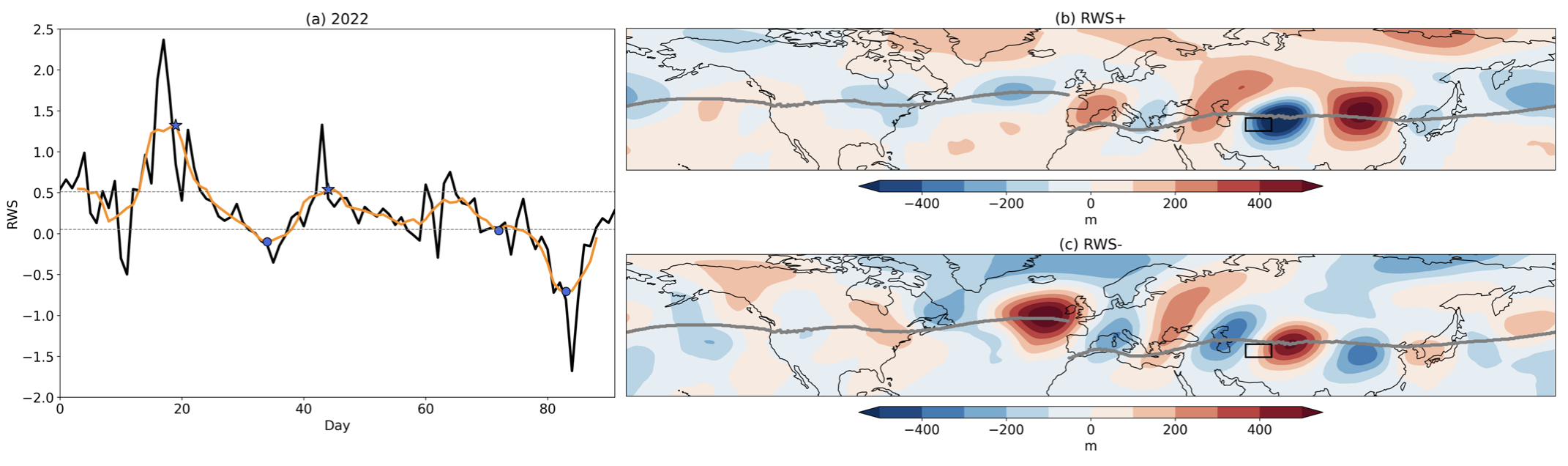}
    \caption{(a) Daily time series of the Rossby wave source (RWS) averaged in the D$\&$W region (black box in (b)) for JJA 2022. The raw time series is shown (black line) together with a 7-day smoothed series (orange line) and days that are included in the composites of anomalously high (blue stars) and low (blue circles) RWS events. Dashed lines represent the climatological 20th and 80th percentiles of the smoothed RWS. (b) Composites of the non-zonal component of z200 for strong RWS events. (c) As in (b) but for weak RWS events. Grey lines in panels (b) and (c) identify the respective position of the summer subtropical jet. All data are from ERA5.}
    \label{fig:rws_example}
\end{figure}

Rossby waves triggered by subtropical convection, that propagate eastward along the westerly subtropical jet, can circumnavigate the hemisphere on a timescale of 1–2 weeks \citep{Hoskins1993, Wirth2018}. To characterize the subsequent propagation of Rossby waves initiated by the ISM, we use the RWS diagnostic to construct lagged composites of these events. To do this we first smooth the daily ERA5 RWS time series in the D$\&$W region with a 7-day running mean, shown in Figure~\ref{fig:rws_example}(a) for the year 2022 as an example. Then, we define anomalous RWS events as those above or below the 80th and 20th percentiles of the smoothed daily RWS climatology, respectively. RWS peaks are selected as the days with the highest (lowest) RWS values during an anomalously high (low) RWS event (blue stars and circles in Fig.~\ref{fig:rws_example}(a), respectively). Finally, lagged composites of daily z200 are made from the high and low RWS peaks across all years. This results in around 100 events included in each of the high and low RWS composites. The ERA5 thresholds for anomalous RWS events are then used to select anomalous RWS events in the seasonal hindcast simulations and create composites in the model. The ERA5 thresholds are used to select events in the model to allow for a fair comparison with ERA5 and to ensure we are identifying occasions when the conditions in the D$\&$W region are truly favourable for wave development as the model percentiles may be biased.

Composites of z200 on days with high and low RWS values in ERA5 are shown in Figure~\ref{fig:rws_example}b, c. On days with extreme RWS values (both high and low) there is an amplified wave already well developed over Eurasia. The waves have similar structure but opposite phase for strong and weak RWS events. The RWS is calculated using the divergence and gradients in absolute vorticity. The gradient in vorticity (inferred from the geopotential height anomalies shown in Fig.~\ref{fig:rws_example}) is clearly strong and of opposite sign in the D$\&$W region for strong and weak RWS events.

It is evident that when the RWS is anomalously strong there are circulation anomalies extending from the North Atlantic to Eurasia. The diagnostic is thus not identifying occasions when a wave is initially developing but rather when strong circulation anomalies have already developed in the D$\&$W region. We next use a temporally lagged composite analysis to disentangle whether strong RWS events are predominately diagnosing eastward propagating wave events or high RWS values are simply reached due to amplified waves propagating from Europe. 

\begin{figure}[ht] 
    \centering
    \includegraphics[width=\linewidth]{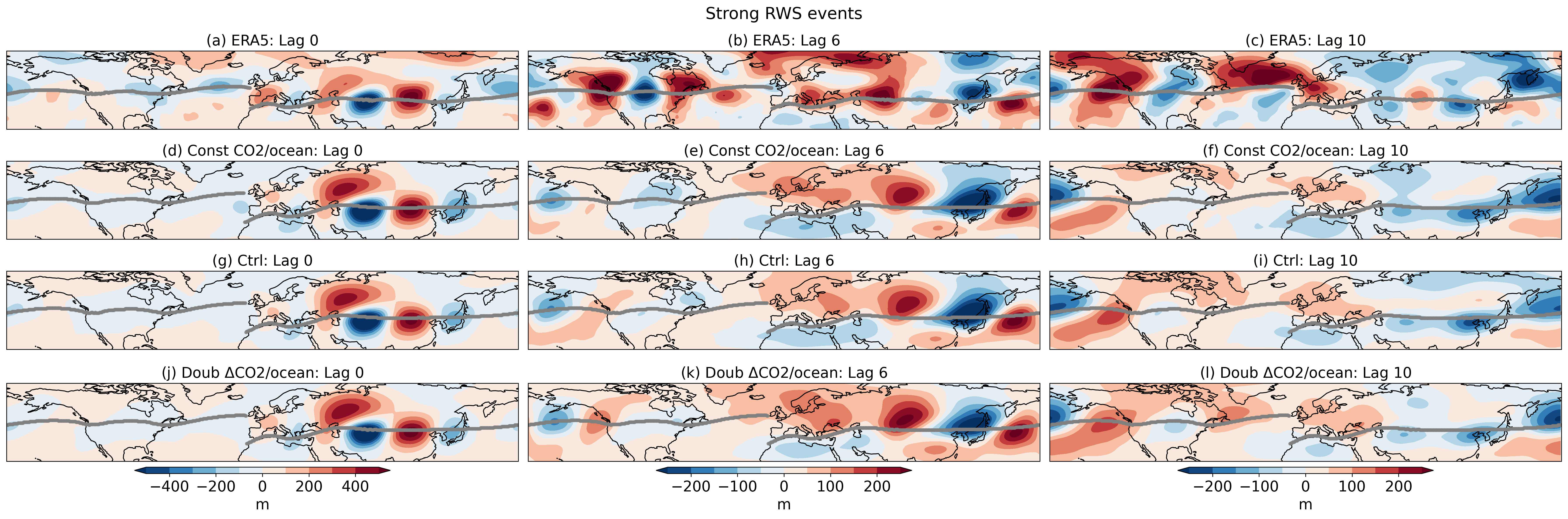}
    \caption{Circulation response to an increased RWS. Composite anomalies of geopotential height at 200~hPa on strong RWS events at a lag of 0 days (left column), 6 days (middle) and 10 days (right). Anomalies are shown in ERA5 (top row), and in the CONST (second row), CTRL (third row) and DOUB (bottom row) seasonal hindcast experiments.}
    \label{fig:rws_comp}
\end{figure}

Lagged composite anomalies are first calculated for days following the RWS peaks. Anomalies are calculated in both ERA5 and the seasonal hindcast experiments and are shown in Figure~\ref{fig:rws_comp}. All ensemble members are combined to create a single composite for each hindcast experiment, meaning there are many more events included (around 3000 compared to the approximately 100 in ERA5). In ERA5, there is a wave anomaly present over Eurasia at lag 0 (Fig.~\ref{fig:rws_comp}a, as already shown in Fig.~\ref{fig:rws_example}b). Strong RWS events in the D$\&$W region are then followed by an eastward propagating Rossby wave that first develops over North America at a lag of 6 days (Fig.~\ref{fig:rws_comp}b), and then over the Atlantic and Europe by day 10 (Fig.~\ref{fig:rws_comp}c). 

The wave structure at the time of a strong RWS event (lag 0) is generally similar in the seasonal experiments as in ERA5 (left column in Fig.~\ref{fig:rws_comp}), with a high-low-high pattern over Asia along the subtropical jet. Given all ensemble members are included in the experiments' composites this suggests the anomalies over Eurasia are consistently found across the ensemble members when the RWS is strong. The RWS diagnostic may also be amplified when a Rossby wave is already developed over Europe, linked to the two-way interaction between the CGT and ISM \citep{Ding2005, Beverley2019}. The anomalies are however much weaker over Europe than Asia (note the colourscale saturates). Considering negative lags reveals there is no coherent wave propagation from upstream for days prior to strong RWS events (supplementary Figure~\ref{fig:neglags}), and the wave signature over Europe may reflect occasions when a hemispheric wave pattern persists following peak RWS events. This suggests the RWS diagnostic is identifying waves being generated primarily near the D$\&$W region and not consistently influenced by wave trains propagating from the North Atlantic across Europe.
    
The eastward propagation in days following the peak RWS events is not as strong in the seasonal experiments. At day 5, when there is a clear signal over North America in ERA5, there is only a weak signal in the model. The eastward propagation of the wave from Eurasia to the western Pacific is well captured, but the tripole over North America is not. By day 10, there is little wave development over the North Atlantic in the experiments. This may suggest error in the model wave response, possibly related to the position or intensity of the waveguide (subtropical jet, discussed in section~\ref{sec:jet}). Alternatively, wave propagation could be occurring efficiently in the model but differences in the wave phase across the ensemble may mask any signal in the composite shown here (there are many more cases included in the model composite than ERA5 as we have 51 ensemble members). Both of these possibilities are explored below.
    
Wave propagation is improved in DOUB. For example, anomalies over North America and the North Atlantic are stronger and more like ERA5. Comparing pattern correlations and RMSEs reveals a consistent improvement in DOUB (and degradation in CONST) across lead times (not shown). This is consistent with the improved RWS in the DOUB experiment. CONST shows a weaker response than CTRL. Across the experiments, we see an improvement in wave response with increasing CO$_{2}$ and associated ocean warming, in agreement with the increasing trend amplitude with CO$_{2}$ and ocean warming seen in Figure~\ref{fig:z200_trend}.

\subsection{Circulation response across the ensemble}

\begin{figure}[ht] 
    \centering
    \includegraphics[width=0.8\linewidth]{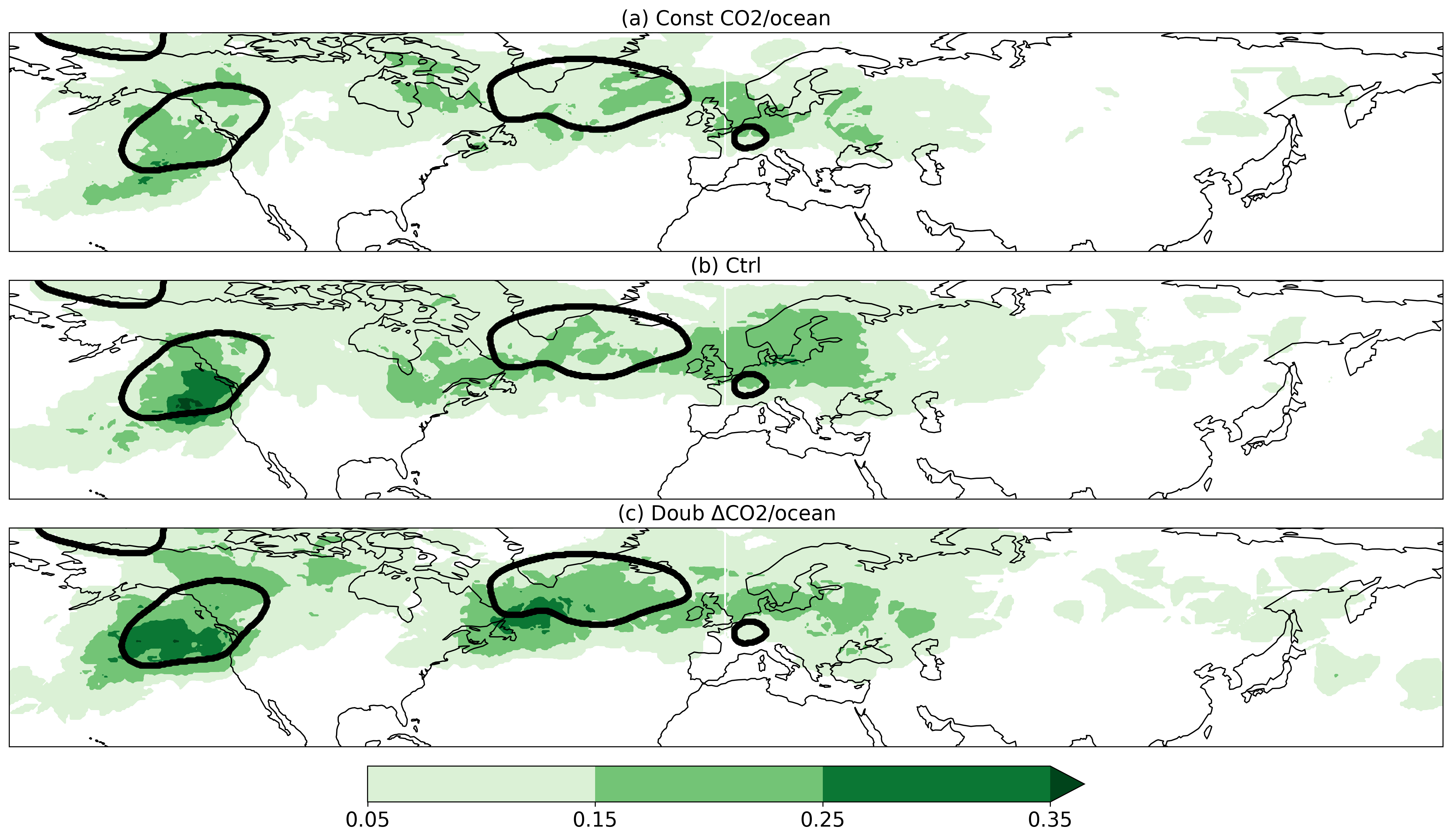}
    \caption{Circulation response across the ensemble. Frequency of strong positive composite anomalies of Z200 following strong RWS events at a lag of 10 days. Black contours show where strong ridges (anomalies greater than 250~m) are found in ERA5 at the same lag.}
    \label{fig:ridge_freq}
\end{figure}

The lagged response to strong RWS events shown in Figure~\ref{fig:rws_comp} combines the response across all ensemble members. It is also informative to consider the response in individual members, as it could be the case that they feature hemispheric wave propagation, but the waves are out of phase in different members and therefore averaged out when compositing across members. To see if a weak wave response in the model is due to waves of different phases, we calculate the frequency of strong positive z200 anomalies (i.e. ridges) occurring 10 days after strong RWS events. Specifically, we create binary masks identifying grid points as either within a ridge or not on the tenth day following every strong RWS event in every ensemble member. The frequency of grid points being in a ridge across all events and all members is then calculated. If amplified waves with consistent geographical locations were evident in the ensemble following strong RWS events, we would expect to find geographically confined peaks in ridge frequency. If amplified waves were not often evident in the ensemble following strong RWS events, we would expect to find low ridge frequency across the domain. And if amplified waves of different phases were produced in the ensemble, we would expect a broad region of moderate frequencies across North America, the North Atlantic and Europe. The frequency of amplified ridges 10 days after peak RWS events are shown in Figure~\ref{fig:ridge_freq}.

All experiments have localised high ridge frequency over the Pacific Northwest, in agreement with ERA5. CTRL and CONST have a broad region of weak positive ridge frequencies across the North Atlantic and into Europe. This suggests some amplified waves of different phases are being produced but the low frequency values reveal they are rare across the ensemble. DOUB has a higher, more localised peak frequency over the North Atlantic, in better agreement with ERA5, again pointing towards improvements in the model hindcast experiments when the forcing from CO$_2$, and in particular its accumulated effect in the ocean, is amplified.

Overall, the moderate frequencies of amplified ridges across the North Atlantic and into Europe suggest that some waves of different phases are propagating in the model ensemble. The phase is generally more consistent, and closer to ERA5 in DOUB. This potentially relates to changes in the representation of the subtropical jet across the experiments, we discuss this in section~\ref{sec:jet}.

\subsection{Weak Rossby wave source events}

\begin{figure}[ht] 
    \centering
    \includegraphics[width=\linewidth]{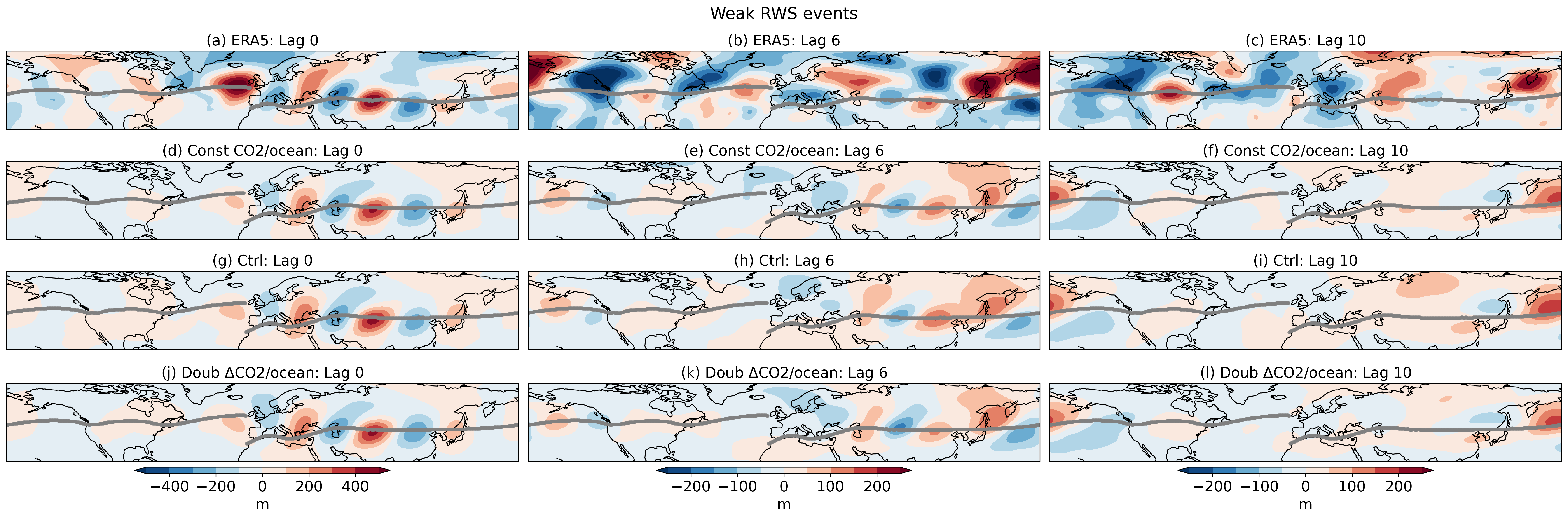}
    \caption{Circulation response to a reduced RWS. Lagged composite anomalies of geopotential height at 200~hPa as shown in Figure~\ref{fig:rws_comp} but for anomalously low RWS events.}
    \label{fig:low_rws_comp}
\end{figure}

Given that, at lag 0, there is a wave identified over Eurasia for both high and low RWS days (Fig.~\ref{fig:rws_example}), we now also consider the lagged response to anomalously low RWS events (shown in Figure~\ref{fig:low_rws_comp}). In ERA5, weak RWS events in the D$\&$W region are also associated with a wave train, initially present over Eurasia (at lag 0) that then develops downstream over North America (at lag 6 days) and then over the North Atlantic and towards Europe (at lag 10 days). The wave is of similar structure and magnitude, but of opposite phase, to that seen for strong RWS events. 

The wave response in the case of low RWS events does not bear similarity to the circulation trend shown in Figure~\ref{fig:z200_trend}. For example, the anomaly to the east of the Caspian Sea is positive and the tripole over North America is reversed. The wave response to strong RWS events has closer resemblance to the trend pattern, in agreement with the increasing trend in the RWS and hence the decreasing likelihood of waves associated with very low RWS values occurring in recent years. Like for strong RWS events, the wave response is well represented in the model at a lag of 0 days over Eurasia (the North Atlantic anomaly is missing in the model) but again no coherent wave propagation follows these events. There is little difference between the seasonal hindcast experiments in this case. 

\subsection{Jet changes}
\label{sec:jet}

\begin{figure}[ht] 
    \centering
    \includegraphics[width=\linewidth]{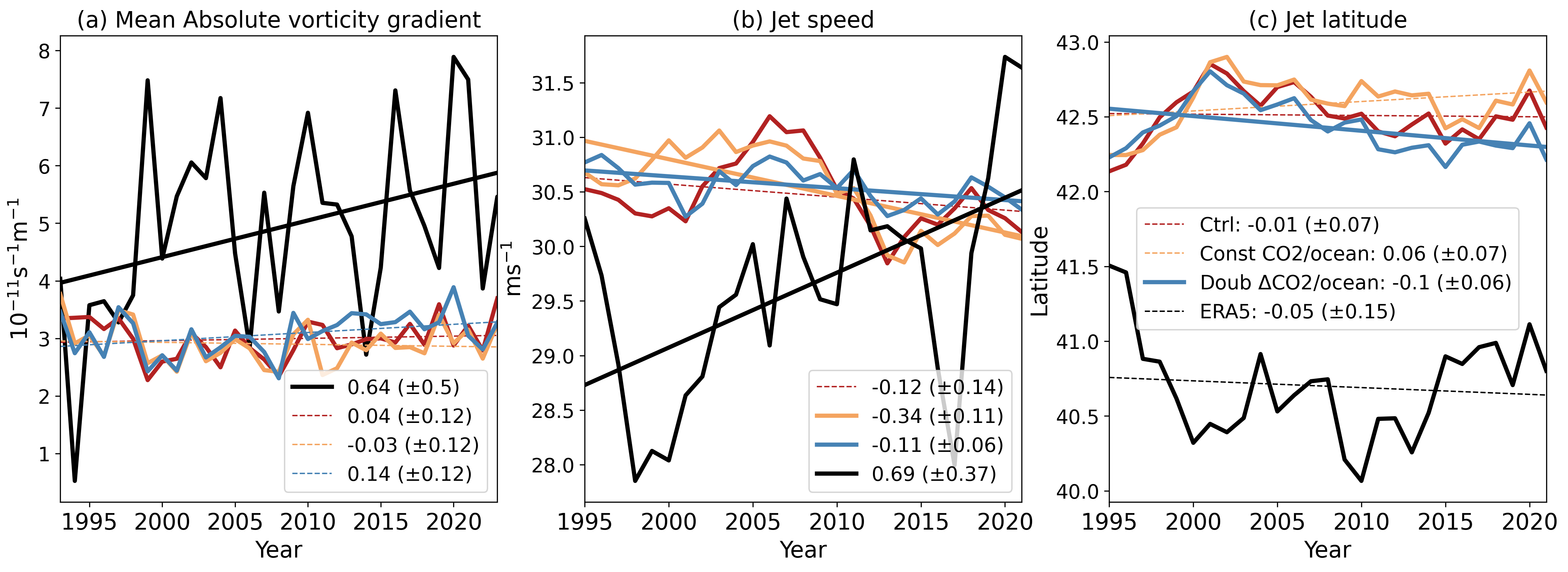}
    \caption{Trends in features of the subtropical jet. Time series of: (a) the meridional gradient in absolute vorticity averaged over the D$\&$W region, (b) the speed of the subtropical jet, and (c) the latitude of the subtropical jet. All diagnostics are JJA averages and are shown for ERA5 and the ensemble mean of the seasonal hindcast experiments. The value of each trend (per decade) and its uncertainty are included in the legend of each panel. Significant trends (p$<$0.05) are indicated with solid lines and insignificant ones with dashed lines.}
    \label{fig:jet_series}
\end{figure}

The Rossby wave propagation highlighted in the previous section is enabled by the waveguidability of the subtropical jetstream: strong potential vorticity gradients associated with the jet confine wave propagation along its core \citep{Hoskins1993}, with generally a stronger and narrower jet acting as a more efficient waveguide \citep{Manola2013, Wirth2021}. To understand how the Asian subtropical jet has evolved over recent decades, we calculate an index for the subtropical jet latitude and speed (defining the Asian region as 60--120$^{\circ}$, described in section~\ref{sec:meth}). We additionally use the meridional gradient of absolute vorticity (a term used in the RWS diagnostic) as a measure of jet strength localised to the D$\&$W region. The jet diagnostics are presented in Figure~\ref{fig:jet_series} for ERA5 and the seasonal hindcast experiments. Note that the gradient in absolute vorticity is averaged over the D$\&$W region and is therefore not designed to be representative of the Asian subtropical jet as a whole but is a measure of jet strength in the region central to the CGT.

In ERA5, the strength of the Asian subtropical jet, both locally in the D$\&$W region (Fig.~\ref{fig:jet_series}a) and across the Asian sector as a whole (Fig.~\ref{fig:jet_series}b), has significantly increased over the period considered, consistent with the trend in the circulation to a more wavy upper-level flow. Trends in the Asian subtropical jet speed in the seasonal hindcasts are weaker and often not significant and indeed of the wrong sign. This may be because we consider the ensemble mean of the hindcasts as opposed to one realisation of the climate system as in ERA5. In individual members of the bootstrapped ensemble, positive trends are evident, with the ERA5 trend included in the tail of the ensemble distribution (not shown). Trends are improved in DOUB, consistent with the improved Rossby wave propagation for this experiment shown in the previous section (Fig.~\ref{fig:rws_comp}). This improvement is consistent across the bootstrapped ensemble (not shown).

The latitude of the subtropical jet is also important in its role as a waveguide. The strong gradients associated with the jet need to be located close to the circulation anomalies caused by the upper-level divergence associated with anomalous deep convection for Rossby waves to develop. There has been no significant change in the latitude of the Asian STJ in ERA5 (Fig.~\ref{fig:jet_series}c). The increase in the RWS in this region is therefore attributed to a more intense jet rather than a shift in jet position. The jet is located too far poleward in the seasonal hindcast experiments, with a mean bias of around 2 degrees. The jet is shifted slightly equatorward in DOUB, reducing the bias and potentially allowing for the improved Rossby wave propagation seen in Figures~\ref{fig:rws_comp} and~\ref{fig:ridge_freq}. 

\section{Discussion}
\label{sec:discuss}

In the previous sections, we demonstrated that the RWS in the D$\&$W region is associated with the propagation of Rossby waves along the subtropical jet (Fig.~\ref{fig:rws_comp}), with the resulting wave development resembling the wave-like structure evident in the circulation trend (Fig.~\ref{fig:z200_trend}(a)). While the lagged composites characterise variability on synoptic timescales, the circulation trend reflects decadal changes in seasonal-mean fields. An increase in the frequency of such synoptic wave-propagation events, associated with the observed increase in RWS, could therefore contribute to the decadal circulation trends. This enhanced wave propagation is consistent with the intensification of the subtropical jet over Asia, which provides increasingly favourable conditions for efficient downstream Rossby-wave development.

This interpretation is supported by the results from the seasonal hindcast experiments, plus the differences between the experiments. In the Double $\Delta$CO$_2$/ocean (DOUB) experiment, we find stronger trends in both the weakening of the monsoon and strengthening of the RWS in the Ding$\&$Wang (D$\&$W) region. Jet position biases are also reduced in DOUB, which may enable better Rossby wave propagation seen in this experiment compared to the control (CTRL) and Constant CO$_2$/ocean (CONST) experiments. The consistency in the differences between the experiments and ERA5 shown here, from the weakening Indian summer monsoon (ISM), corresponding differences in the Rossby wave source (RWS), through changes in the subtropical jet (STJ) and cumulating in different wave propagation and different circulation trends (all being strongest in DOUB among the experiments and all experiments weaker than ERA5) provide evidence that the monsoon (and RWS) are important for the observed trend in the midlatitude circulation.  

The mechanism linking the ISM to circumglobal wave patterns is well established, via the CGT \citep{Ding2005}, with trends in these mechanisms shown here to be favourable for the observed midlatitude circulation trend. Other processes are undoubtedly contributing to the circulation trend, Rossby wave triggered in other regions such as the tropical Pacific or Atlantic \citep{Kosaka2006, Smith2012} for example. Recently, \citet{Happe2025} found that the hemispheric wave trend seen in observations may be the superposition of two distinct wave trains, one over Eurasia and one over North America. The wave trains in these two regions were shown to have different SST and OLR anomalies in the weeks preceding their development. Significant circulation anomalies were, however, present outside of the two distinct regions considered in \citet{Happe2025}, suggesting larger scale wave patterns could also be contributing to the circulation trend, as shown here. It is thus likely that several different mechanisms are contributing to the overall trend, with the interplay between the different time scales of teleconnections and multi-decadal trends adding complexity. 

Another aspect that warrants further attention is the two-way interaction between the ISM and circulation anomalies over Eurasia. Not only do fluctuations in the strength of the ISM promote a hemispheric wavelike response \citep{Ding2005}, facilitated by the waveguidability of the STJ \citep{Hoskins1993}, circulation anomalies over Europe can also influence the strength of the ISM. Large scale circulation anomalies can develop over Europe (irregardless of the ISM) associated with barotropic instability in the exit region of the North Atlantic jet \citep{Ding2005}, with a wave train extending from Europe to Asia that develops along the strong background STJ in this region. These circulation anomalies can in turn modify the monsoon circulation via changes to the wind and stability fields in the region to the northwest of India. We focus on the more active monsoon scenario here, where the monsoon drives a midlatitude circulation response, and have shown that the wave response is amplified and of opposite phase during years with strong and weak ISMs. Whilst the opposite scenario (where circulation anomalies over Eurasia influence the ISM) may be a factor, composite anomalies based on the RWS at negative lags (shown in Figure S1) do not show persistent anomalies over Eurasia, confirming the RWS diagnostic is identifying occasions when the ISM is driving a midlatitude circulation response. 

\begin{figure}[ht] 
    \centering
    \includegraphics[width=\linewidth]{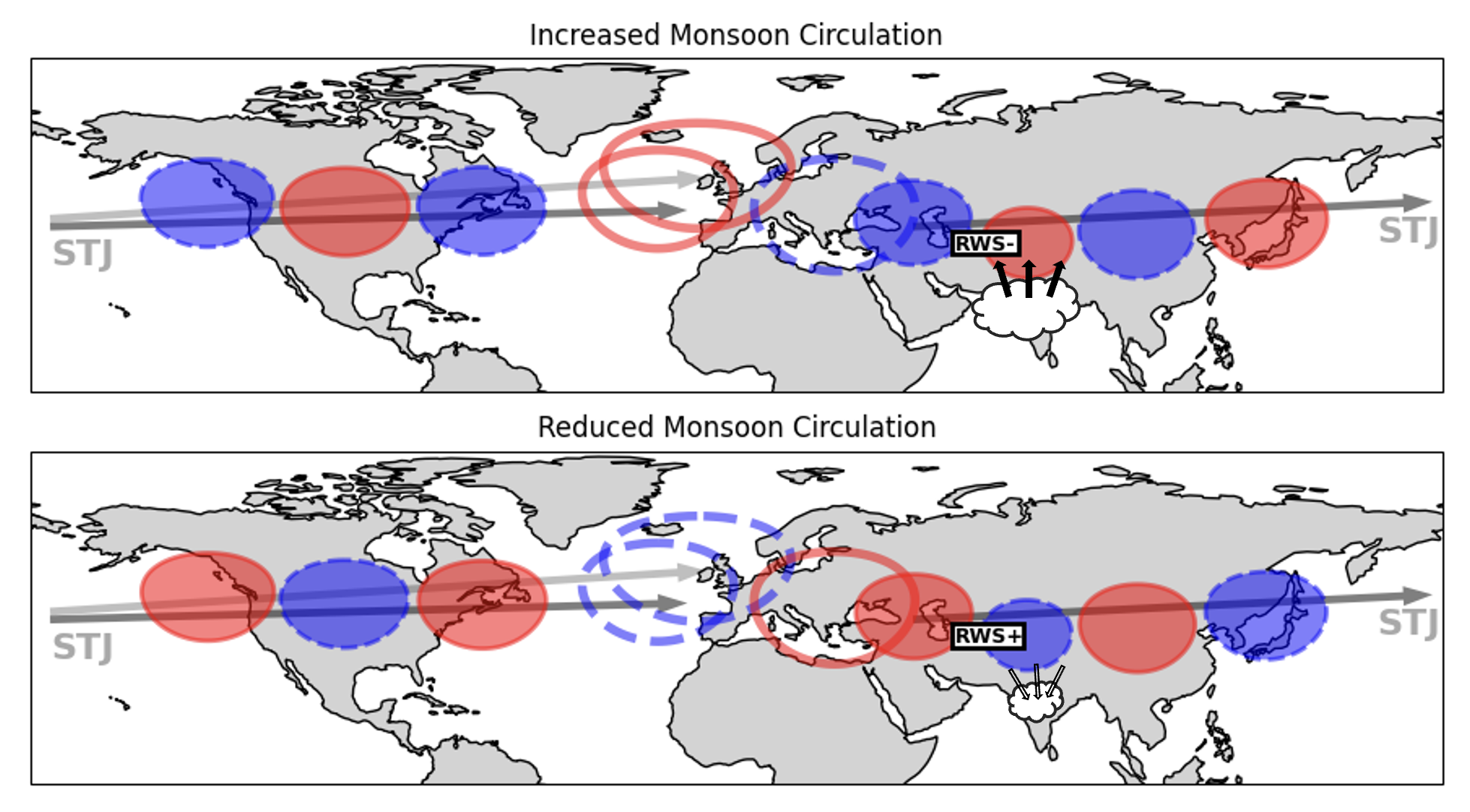}
    \caption{Schematic representation of the dynamic response of the midlatitude circulation and D$\&$W RWS to fluctuations in the intensity of the Indian summer monsoon. Red and blue regions represent regions of anomalously high and low z200, respectively. Filled contours depict anomalies that form in consistent locations whilst those unfilled represent anomalies in which their location has more case-to-case variability. The subtropical jet is depicted by the grey arrows. Anomalous divergence or convergence associated with the ISM is illustrated by the black arrows.}
    \label{fig:schematic}
\end{figure}

The circulation response to changes in the monsoon circulation is summarised in Figure~\ref{fig:schematic}. Two scenarios are depicted in Figure~\ref{fig:schematic}. For simplicity, we display two symmetric patterns comparing strong and weak monsoon circulation, but in reality slight phase and amplitude differences will of course be observed. The first represents seasons with a stronger than normal Indian summer monsoon. A stronger than average monsoon generates a high pressure anomaly to the north of India (due to poleward moving air masses associated with divergent outflow from the monsoon convection). This circulation response can be seen in the circulation composites based on the Monsoon Hadley index (MHI) and RWS shown in Figures~\ref{fig:mhi_rws} and \ref{fig:rws_example}, respectively. This circulation anomaly develops in the region of the climatological subtropical jet and can therefore trigger the downstream development of Rossby waves. A tripole circulation anomaly forms over North America and then anomalies develop over the North Atlantic and Europe. The circulation response over Europe has less a clearly defined location and the anomalies form in less clearly defined locations across cases (represented in Fig.~\ref{fig:schematic} by the multiple unfilled contours in this region). This is likely due to the larger variability in the North Atlantic jet position and strength than in the subtropical jet over Eurasia, with, for example, a more tilted North Atlantic jet shifting the circulation anomalies to the northwest. Circulation anomalies over Europe can nevertheless reinforce the wave pattern and lead to persistent hemispheric wave anomalies \citep{Petoukhov2013}.

The response is largely opposite for seasons when the summer monsoon is unusually weak. A weaker monsoon induces a low pressure anomaly to the northwest of India, resulting from weaker than average divergent outflow in the region. This cyclonic anomaly is equally as effective in producing a wave response along the STJ as the high pressure anomaly that is triggered by a strong monsoon, and a similar wave response then develops around the northern hemisphere with an opposite phase to that for strong ISM seasons. If the recent trend of a weakening summer monsoon continues, more wave events of the type in Figure~\ref{fig:schematic} (b) would be expected to occur which would contribute to a continuation of the circulation trend observed. 

The summer of 2026, infamous for extreme and persistent European temperatures, serves as a timely example of the monsoon's influence on the midlatitude circulation and the subseasonal variability in the relevant processes discussed herein. JJA 2026 featured the development of a strong El Ni\~no, an overall suppressed ISM (and increased RWS), and a persistent anticyclonic circulation over Europe. Ongoing work is focused on exploring the role of El Ni\~no and the ISM on the midlatitude circulation in summer 2026 in more detail.

\section{Conclusions}
\label{sec:con}

We conclude by returning to the research questions posed in the introduction.
\begin{enumerate}
    \item Is the summer midlatitude circulation trend related to changes in Rossby waves triggered by the Indian summer monsoon (ISM) as part of the circumglobal-teleconnection (CGT) mechanism?

    Recent 30-year trends in the ISM and Rossby wave source (RWS) have been shown to be conducive for increased extratropical Rossby wave propagation. The ISM has weakened in recent decades and summers with a weak monsoon tend to have an amplified RWS in the D$\&$W region. A strong RWS in the D$\&$W region was demonstrated to initiate Rossby waves that develop hemispherically (on synoptic time scales) with a consistent phase across most of the northern hemisphere. An intensifying subtropical jet in recent decades allowing for more efficient hemispheric propagation of Rossby waves. The phase of the wave resembles many of the features of the midlatitude circulation trend observed. Summers with weaker ISMs have become more frequent and therefore so have occasions when hemispheric waves of this phase develop. 
    
    \item How well is the circulation trend, and associated physical mechanisms, represented in ECMWF's seasonal prediction system?

    A hemispheric amplified wave trend is largely absent in the seasonal hindcasts. A wave like pattern is seen in the model trends but the distinct wavenumber 5 pattern is lacking and their centres of action are in different locations. A decreasing trend in z200 in the localised region northwest of India, critical for Rossby wave development and circumglobal teleconnections \citep{Ding2005}, is present across all hindcast experiments, pointing to a forced response in the circulation in this region. This circulation pattern is related to the weakening ISM (the hindcast experiments all simulate a reduction in monsoon intensity like observed). The hindcast experiments also capture the increasing RWS trend, albeit with much weaker amplitude, in the ensemble mean. The model response to strong RWS events, however, is lacking. Despite the model response at 0 lag having a wave pattern over Eurasia like ERA5, the following wave development over North America and Europe over the next 10 days is much weaker in the model (it is not clearly detectable in the ensemble mean). The lack of clear hemispheric wave propagation may be related to the subtropical jet being located too far north in the model, and therefore circulation anomalies induced by the ISM less conducive for initiating a wave response. An increasing trend in the jet intensity, acting to increase its effectiveness as a waveguide, is also underestimated in the models and could be responsible for the lack of hemispheric wave response in the model.
    
    \item What is the role of external forcing in the summer circulation trend?

    Counter-factual seasonal hindcasts with modified forcing from CO$_2$ and altered ocean initial states were used to explore this question. A wave like pattern present in the ensemble mean of the hindcast experiments (as well as in a mulitmodel CMIP6 mean) suggests the increasingly amplified upper-level flow is a forced response to increased CO$_{2}$ and its impact on ocean warming. The counter-factual experiments reveal an increase in amplitude of the trend pattern with increasing forcing from CO$_2$ and warming oceans, further supporting a wavy upper-level circulation as a forced response. The forcing experiments also indicate that the model representation improves (consistently across the various mechanisms considered) when forcing from CO$_{2}$ and its impacts on oceans are increased: the circulation trend pattern becomes more similar to ERA5; trends in the model RWS, ISM and Asian STJ are represented more realistically; and the lagged circulation response to strong RWS events is improved. Overall, these findings suggest that the model may not be responding strongly enough to increasing CO$_{2}$ concentrations, and, in particular, the associated forced pattern of ocean warming.
   
\end{enumerate}

Summer temperatures have warmed rapidly over Europe thanks in part to a trend in the atmospheric circulation that favours warm anomalies in the region \citep{Teng2022}. If this trend towards a more amplified upper-level flow pattern is a forced response to climate change, as suggested by the results presented herein, a continuation of the increased European warming is to be expected. Our results also highlight the importance of the Indian summer monsoon (ISM) for northern hemispheric circulation patterns, as previously reported \citep[e.g.][]{Ding2005, Beverley2019}. Forced changes in the ISM therefore need to be well understood and robustly represented in models if we are to understand future changes in the midlatitude circulation, including over Europe. This is key for understanding future surface weather extremes. The complexity and variety of processes that are relevant for the monsoon's interaction with the midlatitude flow, from deep convection in the monsoon to the strong meridional and vertical gradients associated with the jet stream, makes this a challenging, yet increasingly important, problem for the scientific community.
\\ \\

\textbf{Code and data availability} 
\newline
The ERA5 data are available via the C3S datastore (https://cds.climate.copernicus.eu/datasets/reanalysis-era5-complete?tab=overview), and the CMIP6 data via the Earth System Grid Federation (https://metagrid.esgf-west.org/search). The hindcast experiment data are available through the ECMWF Web API (https://www.ecmwf.int/en/computing/software/ecmwf-web-api) using the DOIs listed below, subject to the terms of use of ECMWF. CTRL is a combination of DOI 10.21957/z96y-yy85 (members 26-51 for years 1993-2019) and DOI 10.21957/vq9r-kc16 (members 1-25 for years 1993-2019 and members 1-51 for years 2020-2023). CONST has DOI 10.21957/15ar-nx92, DOUB 10.21957/swet-fq17, and CLIM-LAND 10.21957/ymds-tm28. The experimental design, model configuration, and initial condition preparation are described in \citet{Mayer2026}. Data analysis and visualisation code are available from the authors upon request.
\\ \\

\textbf{Author Contribution}
\newline
JWM led the writing of the manuscript and performed the majority of the analyses. MM led the model experimentation, with support from DJB. All authors contributed to the design of the study as well as providing feedback and comments on previous drafts of the manuscript. The funding supporting the work was acquired by AW. 
\\ \\

\textbf{Competing interests}
\newline
The authors declare they have no competing interests.
\\ \\

\textbf{Acknowledgements}
This work was financially supported by the EXPECT project, which has received funding from the European Union’s Horizon Europe Framework Programme under Grant Agreement 101137656.

\appendix
\section{} 
\label{appendix}

The CMIP6 models used in this article are listed below, in the format [Modelling centre]: [Model]: [Grid]: [Variant ID]. For more details on the CMIP protocol and model specifications the reader is referred to \citet{Eyring2016} and references therein.

AS-RCEC: TaiESM1: gn: r1i1p1f1, 

AWI: AWI-CM-1-1-MR: gn: r1i1p1f1, 

BCC: BCC-CSM2-MR: gn: r1i1p1f1, 

CAMS: CAMS-CSM1-0: gn: r1i1p1f1, 

CAS: CAS-ESM2-0: gn: r1i1p1f1,

CAS: FGOALS-f3-L: gr: r1i1p1f1, 

CCCma: CanESM5: gn: r1i1p1f1, 

CCCma: CanESM5-CanOE: gn: r1i1p2f1, 

CCCR-IITM: IITM-ESM: gn: r1i1p1f1, 

CMCC: CMCC-CM2-SR5: gn: r1i1p1f1, 

CMCC: CMCC-ESM2: gn: r1i1p1f1, 

CNRM-CERFACS: CNRM-CM6-1: gr: r1i1p1f2, 

CNRM-CERFACS: CNRM-ESM2-1: gr: r1i1p1f2, 

E3SM-Project: E3SM-1-1: gr: r1i1p1f1, 

INM: INM-CM4-8: gr1: r1i1p1f1, 

INM: INM-CM5-0: gr1: r1i1p1f1, 

IPSL: IPSL-CM6A-LR: gr: r2i1p1f1, 

KIOST: KIOST-ESM: gr1: r1i1p1f1, 

MIROC: MIROC6: gn: r1i1p1f1, 

MOHC: HadGEM3-GC31-LL: gn: r1i1p1f3, 

MOHC: UKESM1-0-LL: gn: r1i1p1f2, 

MPI-M: MPI-ESM1-2-LR: gn: r1i1p1f1, 

MRI: MRI-ESM2-0: gn: r1i1p1f1, 

NCC: NorESM2-LM: gn: r1i1p1f1, 

NOAA-GFDL: GFDL-CM4: gr1: r1i1p1f1

NOAA-GFDL: GFDL-ESM4: gr1: r1i1p1f1, 

NUIST: NESM3: gn: r1i1p1f1

\bibliographystyle{copernicus}
\bibliography{refs.bib}

\newpage
\section{Supplementary Material}

\setcounter{figure}{0} 
\renewcommand{\thefigure}{S\arabic{figure}}
\begin{figure}[ht] 
    \centering
    \includegraphics[width=\linewidth]{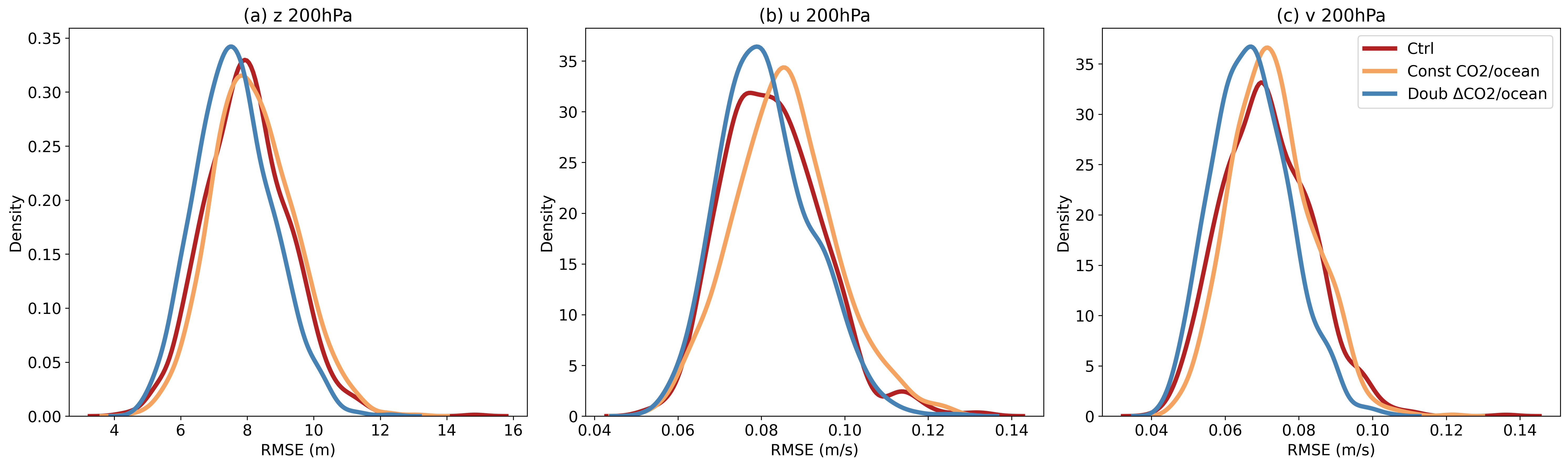}
    \caption{Bootstrapped ensemble distributions of root-mean-square-errors between the ERA5 trend (1993--2023) and individual ensemble member trends in (a) the non-zonal component of the  geopotential height, (b) the zonal and (c) the meridional wind at 200~hPa.}
    \label{fig:rmsedist}
\end{figure}

\begin{figure}[h] 
    \centering
    \includegraphics[width=0.8\linewidth]{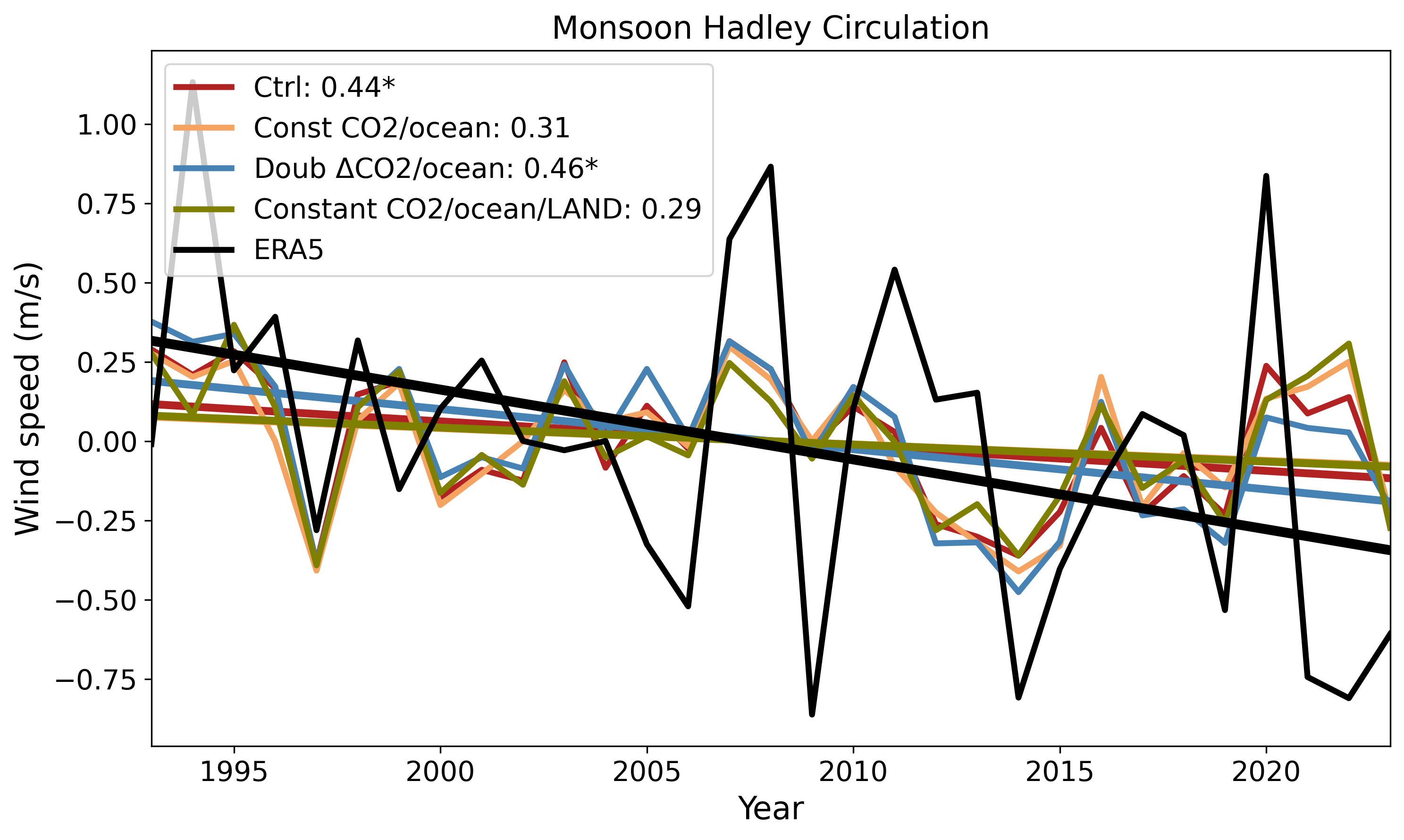}
    \caption{Time series of the Monsoon Hadley circulation index, defined as the vertical wind shear between 850 and 200 hPa in the monsoon region (defined as 70--110$^\circ$E, 10--30$^\circ$E). Values in the legend show temporal correlation between the ensemble mean time series and ERA5, those that are significant are depicted with a star.}
    \label{fig:mhiland}
\end{figure}

\begin{figure}[ht] 
    \centering
    \includegraphics[width=\linewidth]{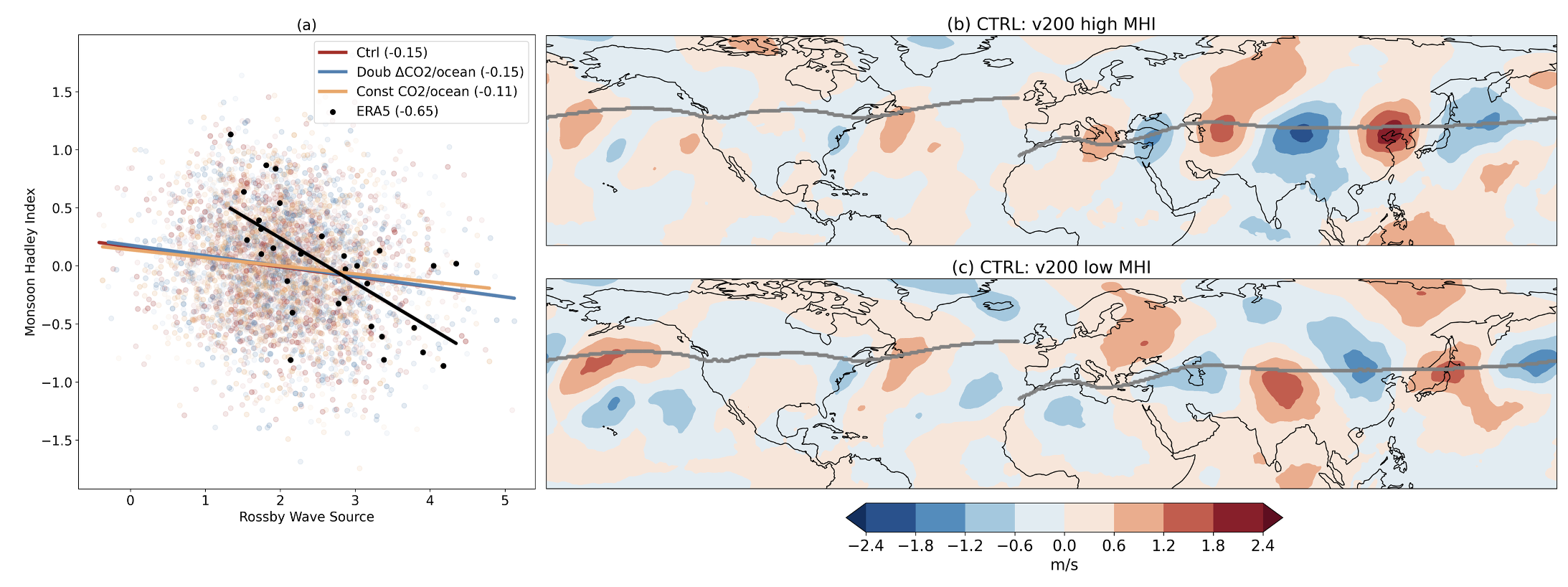}
    \caption{(a) Seasonal mean Monsoon Hadley-circulation Index (MHI) values compared with seasonally averaged Rossby wave source (RWS) in the D$\&$W region in ERA5 and the seasonal hindcast experiments. (b) Composite anomalies of the meridional wind at 200~hPa for seasons when the ISM is anomalously strong in the control experiment. (c) As in (b) but for weak ISM years. Grey lines in each panel identify the position of the summer subtropical jet in ERA5.}
    \label{fig:modelmhicomp}
\end{figure}

\begin{figure}[ht] 
    \centering
    \includegraphics[width=\linewidth]{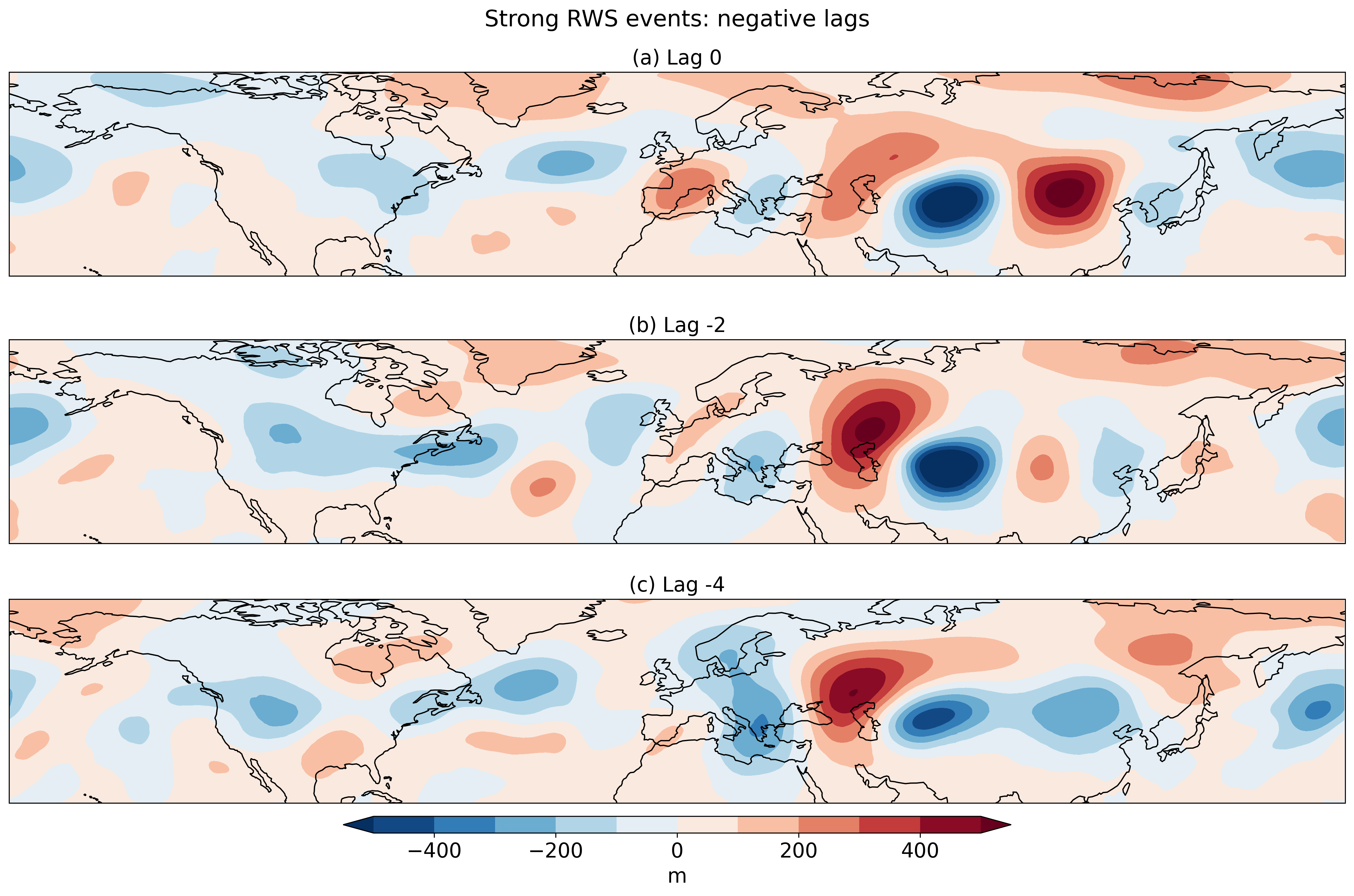}
    \caption{Composite anomalies of geopotential height at 200~hPa on days preceding strong RWS events with lags of 0 days (top panel), 2 days (middle) and 4 days (bottom). Anomalies are shown for ERA5.}
    \label{fig:neglags}
\end{figure}

\end{document}